\newif\ifred
\redtrue

\newif\ifanonym

\newif\iflong
\longtrue

\documentclass[a4paper,USenglish, thm-restate,autoref,numberwithinsect]{lipics-v2021}

\hideLIPIcs
\nolinenumbers

\usepackage{xspace}
\usepackage[disable]{todonotes}
\newcommand{\G}{\mathcal{G}}
\newcommand{\R}{\textnormal{Reach}}
\newcommand{\mE}{\mathcal{E}}

\usepackage{float}

\usepackage{tikz}
\usetikzlibrary{arrows.meta}

\newcommand{\prob}[3]{
\begin{quote}
        \textsc{#1}\\
        \textbf{Input:} #2\\
        \textbf{Question:} #3 
\end{quote}
}

\newcommand{\rr}{\ol{R}}
\newcommand{\ol}[1]{\overline{#1}}

\usepackage{cleveref}
\Crefname{figure}{Figure}{Figures}
\Crefname{claim}{Claim}{Claims}

\newtheorem{rrule}{Reduction Rule}[section]

\newcommand{\E}{\mathcal{E}}

\usetikzlibrary{quotes}
\usetikzlibrary{calc,snakes,shapes,through,arrows}

\newcommand{\NB}{\textsc{Non-Betweenness}\xspace}
\newcommand{\CRS}{\textsc{Connectivity Request Satisfaction}\xspace}

\pgfdeclarelayer{background}
\pgfdeclarelayer{foreground}
\pgfsetlayers{background,main,foreground}

\newcommand{\mArc}[2]{\mArcB{#1}{#2}{0}}

\newcommand{\tArc}[2]{\mArcB{#2}{#1}{0}}

\newcommand{\mArcB}[3]{\mArcBR{#1}{#2}{#3}{black,solid}}

\newcommand{\tArcB}[3]{\mArcB{#2}{#1}{#3}}

\newcommand{\mArcBR}[4]{\draw[thick,-Stealth,bend right =#3, dotted, color = #4] (#1) to (#2);}

\newcommand{\figPatternIn}{
\begin{figure}\centering

\scalebox{.77}{
\begin{tikzpicture}[scale=.8]

\tikzstyle{knoten}=[circle,fill=white,draw=black,minimum height=6pt,minimum width=6pt,inner sep=5pt]

\tikzstyle{knoten2}=[circle,fill=white,draw=black,inner sep=3pt]

\begin{scope}[xshift=0]
\node (qq) at (0,2) {\textbf{(5)}};

\node[knoten2] (u) at (-1,1) {};
\node[knoten2] (v) at (-1.5,-1) {};
\node[knoten2] (w) at (-.5,-1) {};

\node[knoten2] (a) at (1,1) {};
\node[knoten2] (b) at (.5,-1) {};
\node[knoten2] (c) at (1.5,-1) {};

\mArc{u}{v}
\mArc{u}{w}
\mArc{a}{b}
\mArc{a}{c}

\begin{scope}[yshift=-2.5cm]

\node[knoten2] (u) at (0,0) {};
\node[knoten2] (v) at (-1.2,-1.2) {};
\node[knoten2] (x) at (1.2,-1.2) {};
\node[knoten2] (w) at (0,-2.4) {};
\node[knoten2] (b) at (-1.2,-4) {};
\node[knoten2] (c) at (1.2,-4) {};

\draw[thick] (u) edge[bend right=0] node[fill=white]{$1$} (v);

\draw[thick] (u) edge[bend right=0] node[fill=white]{$3$} (x);

\draw[thick] (w) edge[bend right=0] node[fill=white]{$3$} (v);

\draw[thick] (w) edge[bend right=0] node[fill=white]{$1$} (x);

\draw[thick] (v) edge[bend right=0] node[fill=white]{$2$} (b);

\draw[thick] (x) edge[bend right=0] node[fill=white]{$2$} (c);

\draw[thick] (b) edge[bend right=0] node[fill=white]{$3$} (c);

\highlight{u}{c}

\end{scope}

\end{scope}

\begin{scope}[xshift=5cm]
\node (qq) at (0,2) {\textbf{(6)}};

\node[knoten2] (u) at (-1,-1) {};
\node[knoten2] (v) at (-1,1) {};
\node[knoten2] (w) at (1,-1) {};

\node[knoten2] (a) at (1,1) {};

\mArc{u}{v}
\mArc{w}{a}
\mArcB{u}{w}{-30}
\mArcB{w}{u}{-30}

\begin{scope}[yshift=-2.5cm]

\node[knoten2] (u) at (-1,0) {};
\node[knoten2] (v) at (1,0) {};
\node[knoten2] (w) at (-1,-2) {};
\node[knoten2] (a) at (1,-2) {};
\node[knoten2] (b) at (-1,-4) {};
\node[knoten2] (c) at (1,-4) {};

\draw[thick] (u) edge[bend right=0] node[fill=white]{$3$} (v);

\draw[thick] (u) edge[bend right=0] node[fill=white]{$1$} (w);

\draw[thick] (a) edge[bend right=0] node[fill=white]{$2$} (v);

\draw[thick] (a) edge[bend right=0] node[fill=white]{$3$} (w);

\draw[thick] (w) edge[bend right=0] node[fill=white]{$2$} (b);

\draw[thick] (c) edge[bend right=0] node[fill=white]{$3$} (b);

\draw[thick] (c) edge[bend right=0] node[fill=white]{$1$} (a);

\highlight{a}{w}

\end{scope}

\end{scope}

\begin{scope}[xshift=10cm]
\node (qq) at (0,2) {\textbf{(7)}};

\node[knoten2] (u) at (-1,-1) {};
\node[knoten2] (v) at (-1,1) {};
\node[knoten2] (w) at (.5,1) {};
\node[knoten2] (a) at (1,-1) {};
\node[knoten2] (b) at (0,-1) {};

\mArc{v}{u}
\mArc{v}{w}
\mArc{w}{a}
\mArc{w}{b}

\begin{scope}[yshift=-2.5cm]

\node[knoten2] (u) at (0,0) {};
\node[knoten2] (v) at (-1.2,-1.2) {};
\node[knoten2] (x) at (1.2,-1.2) {};
\node[knoten2] (w) at (0,-2.4) {};
\node[knoten2] (b) at (-1.2,-4) {};
\node[knoten2] (c) at (1.2,-4) {};

\draw[thick] (u) edge[bend right=0] node[fill=white]{$4$} (v);

\draw[thick] (u) edge[bend right=0] node[fill=white]{$1$} (x);

\draw[thick] (w) edge[bend right=0] node[fill=white]{$3$} (v);

\draw[thick] (w) edge[bend right=0] node[fill=white]{$4$} (x);

\draw[thick] (v) edge[bend right=0] node[fill=white]{$2$} (b);

\draw[thick] (x) edge[bend right=0] node[fill=white]{$2$} (c);

\draw[thick] (b) edge[bend right=0] node[fill=white]{$3$} (c);

\highlight{u}{w}
\end{scope}

\end{scope}

\end{tikzpicture}
}

\caption{The three patterns that consist of two out-forks that share no arc. For each pattern, a witness on at most six vertices is provided. The red arcs in the witness indicate the location of the pattern in the reachability graph of the witness. Moreover, the vertex with label - (with label +) is some vertex that can reach (can be reached by) every other vertex in the respective temporal graph.}

\label{fig:outForks}
\end{figure}
}

\newcommand{\figPatternInOut}{
\begin{figure}\centering

\scalebox{.77}{
\begin{tikzpicture}[scale=.8]

\tikzstyle{knoten}=[circle,fill=white,draw=black,minimum height=6pt,minimum width=6pt,inner sep=5pt]

\tikzstyle{knoten2}=[circle,fill=white,draw=black,inner sep=3pt]

\begin{scope}[xshift=0]
\node (qq) at (0,2) {\textbf{(11)}};

\node[knoten2] (u) at (-1,1) {};
\node[knoten2] (v) at (-1.5,-1) {};
\node[knoten2] (w) at (-.5,-1) {};

\node[knoten2] (a) at (1,1) {};
\node[knoten2] (b) at (.5,-1) {};
\node[knoten2] (c) at (1.5,-1) {};

\mArc{u}{v}
\mArc{u}{w}
\tArc{a}{b}
\tArc{a}{c}

\begin{scope}[yshift=-2.1cm]

\node[knoten2] (u) at (0,0) {};
\node[knoten2] (v) at (-1.2,-1.2) {};
\node[knoten2] (x) at (1.2,-1.2) {};
\node[knoten2] (w) at (0,-2.4) {};
\node[knoten2] (b) at (-1.2,-3.6) {};
\node[knoten2] (c) at (1.2,-3.6) {};
\node[knoten2] (d) at (0,-4.8) {};

\draw[thick] (u) edge[bend right=0] node[fill=white]{$4$} (v);

\draw[thick] (u) edge[bend right=0] node[fill=white]{$1$} (x);

\draw[thick] (w) edge[bend right=0] node[fill=white]{$1$} (v);

\draw[thick] (w) edge[bend right=0] node[fill=white]{$4$} (x);

\draw[thick] (w) edge[bend right=0] node[fill=white]{$2$} (b);

\draw[thick] (w) edge[bend right=0] node[fill=white]{$5$} (c);

\draw[thick] (b) edge[bend right=0] node[fill=white]{$5$} (d);

\draw[thick] (d) edge[bend right=0] node[fill=white]{$2$} (c);

\draw[thick] (u) edge[bend right=90,looseness=1.3] node[fill=white]{$3$} (d);

\end{scope}

\highlight{u}{w}

\end{scope}

\begin{scope}[xshift=5cm]
\node (qq) at (0,2) {\textbf{(12)}};

\node[knoten2] (u) at (-1,1) {};
\node[knoten2] (v) at (1,1) {};
\node[knoten2] (x) at (0,0) {};

\node[knoten2] (a) at (-1,-1) {};
\node[knoten2] (b) at (1,-1) {};

\mArc{u}{x}
\mArc{v}{x}
\tArc{a}{x}
\tArc{b}{x}

\begin{scope}[yshift=-2.5cm,xshift=-1cm]

\node[knoten2] (u) at (-1,0) {};
\node[knoten2] (v) at (1,0) {};
\node[knoten2] (w) at (-1,-2) {};
\node[knoten2] (a) at (1,-2) {};
\node[knoten2] (b) at (-1,-4) {};
\node[knoten2] (c) at (1,-4) {};
\node[knoten2] (d) at (3,-1) {};

\draw[thick] (u) edge[bend right=0] node[fill=white]{$1$} (v);

\draw[thick] (u) edge[bend right=0] node[fill=white]{$5$} (w);

\draw[thick] (a) edge[bend right=0] node[fill=white]{$5$} (v);

\draw[thick] (a) edge[bend right=0] node[fill=white]{$4$} (w);

\draw[thick] (w) edge[bend right=0] node[fill=white]{$2$} (b);

\draw[thick] (c) edge[bend right=0] node[fill=white]{$4$} (b);

\draw[thick] (c) edge[bend right=0] node[fill=white]{$2$} (a);

\draw[thick] (u) edge[bend right=-60] node[fill=white]{$2$} (d);

\draw[thick] (c) edge[bend right=0] node[fill=white]{$3$} (d);

\highlight{u}{c}

\end{scope}

\end{scope}

\begin{scope}[xshift=10cm]
\node (qq) at (0,2) {\textbf{(13)}};

\node[knoten2] (u) at (-1,1) {};
\node[knoten2] (v) at (0,1) {};
\node[knoten2] (w) at (1,1) {};
\node[knoten2] (a) at (.5,-1) {};
\node[knoten2] (b) at (-1,-1) {};

\mArc{u}{v}
\mArc{u}{b}
\mArc{v}{a}
\mArc{w}{a}

\begin{scope}[yshift=-2.5cm]

\node[knoten2] (u) at (0,0) {};
\node[knoten2] (v) at (-1.2,-1.2) {};
\node[knoten2] (x) at (1.2,-1.2) {};
\node[knoten2] (w) at (0,-2.4) {};
\node[knoten2] (b) at (-1.2,-4) {};
\node[knoten2] (c) at (1.2,-4) {};

\draw[thick] (u) edge[bend right=0] node[fill=white]{$1$} (v);

\draw[thick] (u) edge[bend right=0] node[fill=white]{$5$} (x);

\draw[thick] (w) edge[bend right=0] node[fill=white]{$3$} (v);

\draw[thick] (w) edge[bend right=0] node[fill=white]{$4$} (x);

\draw[thick] (v) edge[bend right=0] node[fill=white]{$2$} (b);

\draw[thick] (x) edge[bend right=0] node[fill=white]{$2$} (c);

\draw[thick] (b) edge[bend right=0] node[fill=white]{$3$} (c);

\highlight{u}{x}

\end{scope}

\end{scope}

\begin{scope}[xshift=15cm]
\node (qq) at (0,2) {\textbf{(14)}};

\node[knoten2] (u) at (-1,1) {};
\node[knoten2] (v) at (1,1) {};
\node[knoten2] (w) at (-1,-1) {};
\node[knoten2] (a) at (0,-1) {};

\mArcB{u}{v}{30}
\mArcB{v}{u}{30}
\mArc{u}{w}
\mArc{a}{u}

\begin{scope}[yshift=-2.5cm]

\node[knoten2] (u) at (-1,0) {};
\node[knoten2] (v) at (1,0) {};
\node[knoten2] (w) at (-1,-2) {};
\node[knoten2] (a) at (1,-2) {};
\node[knoten2] (b) at (-1,-4) {};

\draw[thick] (u) edge[bend right=0] node[fill=white]{$1$} (v);

\draw[thick] (u) edge[bend right=0] node[fill=white]{$3$} (w);

\draw[thick] (a) edge[bend right=0] node[fill=white]{$3$} (v);

\draw[thick] (a) edge[bend right=0] node[fill=white]{$1$} (w);

\draw[thick] (w) edge[bend right=0] node[fill=white]{$2$} (b);

\highlight{w}{u}

\end{scope}
\end{scope}

\end{tikzpicture}
}

\caption{The four patterns that consist of an in-fork and an out-fork that share no arc and for which witnesses exist. For each pattern, a witness on at most seven vertices is provided. 
The red arcs in the witness indicate the location of the pattern in the reachability graph of the witness. Moreover, the vertex with label - (with label +) is some vertex that can reach (can be reached by) every other vertex in the respective temporal graph.}
\label{fig:inoutFork}
\end{figure}
}

\newcommand{\highlight}[2]{
\node[knoten2,fill=blue] (qqq) at (#1) {};
\node[knoten2, fill=red] (ppp) at (#2) {};
}

\renewcommand{\highlight}[2]{
\node[knoten2, label={[inner sep=0pt]center:$-$}] (#1) at (#1) {};
\node[knoten2, label={[inner sep=0pt]center:$+$}] (#2) at (#2) {};
}

\newcommand{\xsquigarrow}[2][]{%
  \mathrel{%
    \sbox0{$\scriptstyle #1$}\sbox2{$\scriptstyle #2$}%
    \pgfmathsetlengthmacro{\sqw}{max(max(\wd0,\wd2)+1.2em,1.8em)}%
    \begin{tikzpicture}[baseline=-0.55ex]
      \draw[->, line width=0.8pt, decorate,
            decoration={snake, amplitude=0.2ex, segment length=0.55em,
                        pre length=0.1em, post length=0.35em}]
        (0,0) -- (\sqw,0);
      \node[above, inner sep=0pt, yshift=0.55ex] at (0.5*\sqw,0) {\usebox2};
      \node[below, inner sep=0pt, yshift=-0.55ex] at (0.5*\sqw,0) {\usebox0};
    \end{tikzpicture}}%
}

\newcommand{\vsquigarrow}[4]{
  \vcenter{\hbox{\begin{tikzpicture}
    \draw[->, line width=0.8pt, decorate,
          decoration={snake, amplitude=0.2ex, segment length=0.55em,
                      pre length=0.1em, post length=0.35em}]
      (0,#1) -- (0,#2);
    \node[overlay, left,  inner sep=0pt, xshift=-0.7ex] at (0,0) {$\scriptstyle #3$};
    \node[overlay, right, inner sep=0pt, xshift=0.7ex]  at (0,0) {$\scriptstyle #4$};
  \end{tikzpicture}}}%
}

\newcommand{\downsquigarrow}[2][]{\vsquigarrow{1em}{-1em}{#1}{#2}}
\newcommand{\upsquigarrow}[2][]{\vsquigarrow{-1em}{1em}{#1}{#2}}

\newcommand{\figAppendix}{
\begin{figure}[h]\centering

\scalebox{.77}{
\begin{tikzpicture}[scale=.8]

\tikzstyle{knoten}=[circle,fill=white,draw=black,minimum height=6pt,minimum width=6pt,inner sep=5pt]

\tikzstyle{knoten2}=[circle,fill=white,draw=black,inner sep=3pt]

\begin{scope}[xshift=0]
\node (qq) at (0,2) {\textbf{(8)}};

\node[knoten2] (u) at (-1,1) {};
\node[knoten2] (v) at (-1.5,-1) {};
\node[knoten2] (w) at (-.5,-1) {};

\node[knoten2] (a) at (1,1) {};
\node[knoten2] (b) at (.5,-1) {};
\node[knoten2] (c) at (1.5,-1) {};

\tArc{u}{v}
\tArc{u}{w}
\tArc{a}{b}
\tArc{a}{c}

\begin{scope}[yshift=-3cm]

\node[knoten2] (u) at (0,0) {};
\node[knoten2] (v) at (-1.2,-1.2) {};
\node[knoten2] (x) at (1.2,-1.2) {};
\node[knoten2] (w) at (0,-2.4) {};
\node[knoten2] (b) at (-1.2,-4) {};
\node[knoten2] (c) at (1.2,-4) {};

\draw[thick] (u) edge[bend right=0] node[fill=white]{$4$} (v);

\draw[thick] (u) edge[bend right=0] node[fill=white]{$1$} (x);

\draw[thick] (w) edge[bend right=0] node[fill=white]{$1$} (v);

\draw[thick] (w) edge[bend right=0] node[fill=white]{$4$} (x);

\draw[thick] (v) edge[bend right=0] node[fill=white]{$3$} (b);

\draw[thick] (x) edge[bend right=0] node[fill=white]{$3$} (c);

\draw[thick] (b) edge[bend right=0] node[fill=white]{$2$} (c);

\end{scope}

\highlight{c}{u}

\end{scope}

\begin{scope}[xshift=5cm]
\node (qq) at (0,2) {\textbf{(9)}};

\node[knoten2] (u) at (-1,-1) {};
\node[knoten2] (v) at (-1,1) {};
\node[knoten2] (w) at (1,-1) {};

\node[knoten2] (a) at (1,1) {};

\tArc{u}{v}
\tArc{w}{a}
\mArcB{u}{w}{-30}
\mArcB{w}{u}{-30}

\begin{scope}[yshift=-3cm]

\node[knoten2] (u) at (-1,0) {};
\node[knoten2] (v) at (1,0) {};
\node[knoten2] (w) at (-1,-2) {};
\node[knoten2] (a) at (1,-2) {};
\node[knoten2] (b) at (-1,-4) {};
\node[knoten2] (c) at (1,-4) {};

\draw[thick] (u) edge[bend right=0] node[fill=white]{$1$} (v);

\draw[thick] (u) edge[bend right=0] node[fill=white]{$3$} (w);

\draw[thick] (a) edge[bend right=0] node[fill=white]{$2$} (v);

\draw[thick] (a) edge[bend right=0] node[fill=white]{$1$} (w);

\draw[thick] (w) edge[bend right=0] node[fill=white]{$2$} (b);

\draw[thick] (c) edge[bend right=0] node[fill=white]{$1$} (b);

\draw[thick] (c) edge[bend right=0] node[fill=white]{$3$} (a);

\highlight{w}{a}

\end{scope}

\end{scope}

\begin{scope}[xshift=10cm]
\node (qq) at (0,2) {\textbf{(10)}};

\node[knoten2] (u) at (-1,-1) {};
\node[knoten2] (v) at (-1,1) {};
\node[knoten2] (w) at (.5,1) {};
\node[knoten2] (a) at (1,-1) {};
\node[knoten2] (b) at (0,-1) {};

\tArc{v}{u}
\tArc{v}{w}
\tArc{w}{a}
\tArc{w}{b}

\begin{scope}[yshift=-3cm]

\node[knoten2] (u) at (0,0) {};
\node[knoten2] (v) at (-1.2,-1.2) {};
\node[knoten2] (x) at (1.2,-1.2) {};
\node[knoten2] (w) at (0,-2.4) {};
\node[knoten2] (b) at (-1.2,-4) {};
\node[knoten2] (c) at (1.2,-4) {};

\draw[thick] (u) edge[bend right=0] node[fill=white]{$1$} (v);

\draw[thick] (u) edge[bend right=0] node[fill=white]{$4$} (x);

\draw[thick] (w) edge[bend right=0] node[fill=white]{$2$} (v);

\draw[thick] (w) edge[bend right=0] node[fill=white]{$1$} (x);

\draw[thick] (v) edge[bend right=0] node[fill=white]{$3$} (b);

\draw[thick] (x) edge[bend right=0] node[fill=white]{$3$} (c);

\draw[thick] (b) edge[bend right=0] node[fill=white]{$2$} (c);

\end{scope}

\highlight{w}{u}
\end{scope}

\end{tikzpicture}
}

\caption{The three patterns that consist of two in-forks that share no arc. For each pattern, a witness on at most six vertices is provided. 
The red arcs in the witness indicate the location of the pattern in the reachability graph of the witness. Moreover, the vertex with label - (with label +) is some vertex that can reach (can be reached by) every other vertex in the respective temporal graph.
Each pattern and its realization are just the inverses (in terms of arc-inversion and time-inversion) of those in~\Cref{fig:outForks}.}
\label{fig:inForks}
\end{figure}

\begin{figure}[H]\centering

\scalebox{.77}{
\begin{tikzpicture}[scale=.8]

\tikzstyle{knoten}=[circle,fill=white,draw=black,minimum height=6pt,minimum width=6pt,inner sep=5pt]

\tikzstyle{knoten2}=[circle,fill=white,draw=black,inner sep=3pt]

\begin{scope}[xshift=0]
\node (qq) at (0,2) {\textbf{(N1)}};

\node[knoten2] (u) at (0,1) {};
\node[knoten2] (v) at (-1,0) {};
\node[knoten2] (w) at (1,0) {};

\node[knoten2] (x) at (0,-1) {};

\mArc{u}{v}
\mArc{u}{w}
\mArc{x}{v}
\mArc{x}{w}

\end{scope}

\begin{scope}[xshift=5cm]
\node (qq) at (0,2) {\textbf{(N2)}};

\node[knoten2] (u) at (0,1) {};
\node[knoten2] (v) at (-1,0) {};
\node[knoten2] (w) at (1,0) {};

\node[knoten2] (x) at (0,-1) {};

\mArc{u}{v}
\mArc{u}{w}
\mArc{v}{w}
\mArc{v}{x}

\end{scope}

\begin{scope}[xshift=10cm]
\node (qq) at (0,2) {\textbf{(N3)}};

\node[knoten2] (u) at (-.5,1) {};
\node[knoten2] (v) at (.5,1) {};
\node[knoten2] (w) at (-1,-1) {};

\node[knoten2] (a) at (0,-1) {};
\node[knoten2] (b) at (1,-1) {};

\mArc{u}{w}
\mArc{u}{a}
\mArc{v}{a}
\mArc{v}{b}

\end{scope}

\begin{scope}[xshift=15cm]
\node (qq) at (0,2) {\textbf{(N4)}};

\node[knoten2] (u) at (-1,-1) {};
\node[knoten2] (v) at (0,1) {};
\node[knoten2] (w) at (1,-1) {};

\mArc{u}{v}
\mArc{w}{v}
\mArcB{u}{w}{-30}
\mArcB{w}{u}{-30}

\end{scope}

\begin{scope}[yshift = -5cm]

\begin{scope}[xshift=0]
\node (qq) at (0,2) {\textbf{(N5)}};

\node[knoten2] (u) at (0,1) {};
\node[knoten2] (v) at (-1,0) {};
\node[knoten2] (w) at (1,0) {};

\node[knoten2] (x) at (0,-1) {};

\tArc{u}{v}
\tArc{u}{w}
\tArc{x}{v}
\tArc{x}{w}

\end{scope}

\begin{scope}[xshift=5cm]
\node (qq) at (0,2) {\textbf{(N6)}};

\node[knoten2] (u) at (0,1) {};
\node[knoten2] (v) at (-1,0) {};
\node[knoten2] (w) at (1,0) {};

\node[knoten2] (x) at (0,-1) {};

\tArc{u}{v}
\tArc{u}{w}
\tArc{v}{w}
\tArc{v}{x}

\end{scope}

\begin{scope}[xshift=10cm]
\node (qq) at (0,2) {\textbf{(N7)}};

\node[knoten2] (u) at (-.5,1) {};
\node[knoten2] (v) at (.5,1) {};
\node[knoten2] (w) at (-1,-1) {};

\node[knoten2] (a) at (0,-1) {};
\node[knoten2] (b) at (1,-1) {};

\tArc{u}{w}
\tArc{u}{a}
\tArc{v}{a}
\tArc{v}{b}

\end{scope}

\begin{scope}[xshift=15cm]
\node (qq) at (0,2) {\textbf{(N8)}};

\node[knoten2] (u) at (-1,-1) {};
\node[knoten2] (v) at (0,1) {};
\node[knoten2] (w) at (1,-1) {};

\tArc{u}{v}
\tArc{w}{v}
\tArcB{u}{w}{-30}
\tArcB{w}{u}{-30}

\end{scope}

\end{scope}

\end{tikzpicture}
}

\caption{The patterns that contain another pattern as a subgraph. Pattern (3) is contained in pattern (N$i$) for every even~$i$ and pattern (4) is contained in pattern (N$i$) for every odd~$i$.
The contained patterns are shown via the red arcs.
Note that each pattern on the second row, that consists of two in-forks, is just the inverse (in terms of arc-inversion) of the one above, that consists of two out-forks, and that (N1) and (N5) are the same pattern.}
\label{fig:nonminimal}
\end{figure}
}

\title{Satisfying Reachability Requests via Undirected Temporal Graphs}



\author{Thomas Bellitto}{Sorbonne University, CNRS, LIP6, F-75005 Paris, France}{thomas.bellitto@lip6.fr}{https://orcid.org/0009-0001-5424-0742}{}

\author{Justine Cauvi}{Inria, DI ENS, Paris, France}{justine.cauvi@inria.fr}{https://orcid.org/0009-0001-5444-8877}{}

\author{Bruno Escoffier}{Sorbonne University, CNRS, LIP6, F-75005 Paris, France}{bruno.escoffier@lip6.fr}{0000-0002-6477-8706}{}

\author{Nils Morawietz}{Institute of Computer Science, Friedrich Schiller University Jena,  Germany}{nils.morawietz@uni-jena.de}{https://orcid.org/0000-0002-7283-4982}{}

\author{Mikhail Raskin}{LaBRI, University of Bordeaux, France}{mikhail.raskin@u-bordeaux.fr}{0000-0002-6660-5673}{}

\authorrunning{T. Bellitto, J. Cauvi, B. Escoffier, N. Morawietz, and M. Raskin} 

\Copyright{Thomas Bellitto, Justine Cauvi, Bruno Escoffier, Nils Morawietz, and Mikhail Raskin}

\acknowledgements{This research was started during the final meeting of the project ANR-22-CE48-0001 (TEMPOGRAL).
The authors would like to thank David Ilcinkas for helpful discussions regarding the realization with only one label per edge.
The authors would also like to thank Arnaud Casteigts for the useful discussions on the structure of optimal solutions for the gossip problem.}

\begin{document}

\maketitle
\begin{abstract}
From the famous gossip problem, it is well known that $2n-4$ is the minimum number of temporal edges a temporally connected graph on $n$ vertices can have. The Connectivity Request Satisfaction (CRS) problem, recently introduced in the literature, generalizes this question to partial connectivity: given a directed graph $R=(V,A)$ called the request graph and an integer $k$, the goal is to determine whether there exists a temporal graph $\mathcal{G}$ on vertex set $V$ with at most $k$ temporal edges such that, for every $(u,v)\in A$, there exists a temporal path from $u$ to $v$ in $\mathcal{G}$.  

In this work, we make the following contributions to the study of CRS. First, we establish the complexity of the problem, which had remained open, by proving that it is NP-complete, even in the very restrictive case where we are asked whether there exists a tree solution. Second, in relation to the gossip problem, we provide a polynomial-time-checkable characterization of request graphs for which $2n-4$ temporal edges are necessary. Finally, we show that for every request graph, there exists an optimal temporal graph that is simple, meaning that no pair of vertices is linked by two or more temporal edges. This was known for the gossip problem, as simple solutions with $2n-4$ edges exist, but remained open for CRS in general.
\end{abstract}

\section{Introduction}

In the gossip problem, we are given a set of $n$ people who all have a piece of information they want to share with everyone else. We can then arrange conversations between two people in which they can share all the information they have been able to gather so far. The problem is to decide which conversations need to happen and when so that everyone learns all the information with as few conversations as possible. We refer the reader to \cite{gossipsurvey} for a survey on gossiping and related problems.

This problem can be reformulated as a problem on temporal graphs. Temporal graphs are defined by a set of vertices and a set of  temporal edges, which are edges associated with the time at which they appear \cite{Kempe}. 
They are a very powerful model that finds applications in a wide range of areas. Journeys (temporal paths) in temporal graphs need to use edges with increasing time labels and are at the core of many well-studied notions including connectivity. 
A temporal graph is said to be temporally connected if there exists a journey from every vertex to every other. 
Hence, the gossip problem asks how many edges are required for a temporal graph to be temporally connected. This problem can be posed with undirected temporal graphs, where temporal edges can be used in both directions (this is what happens in the gossip problem, where the information travels both ways during a conversation) or with directed temporal graphs (for example, if the users send each other messages or if we design a transport network where we want to connect a set of cities with as few buses as possible). 
These problems have been solved by several authors independently \cite{gossip1, gossip2},  and the answer is that $2n-4$ temporal edges are required for an undirected temporal graph to be temporally connected (for $n\geqslant 4$) and $2n-2$ for a directed temporal graph (see~\cite{HararySchwenk1974,minCRS}).

\begin{figure}[!h]
\begin{subfigure}{0.24\linewidth}
\centering{\includegraphics{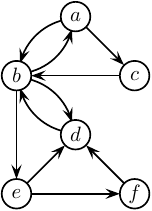}}
\caption{}\label{figcrs1}
\end{subfigure}
\begin{subfigure}{0.24\linewidth}
\centering{\includegraphics{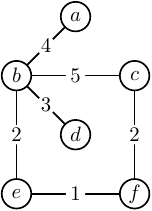}}
\caption{}\label{figcrs2}
\end{subfigure}
\begin{subfigure}{0.24\linewidth}
\centering{\includegraphics{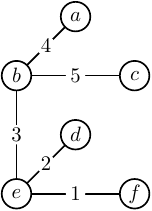}}
\caption{}\label{figcrs3}
\end{subfigure}
\begin{subfigure}{0.24\linewidth}
\centering{\includegraphics{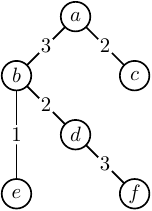}}
\caption{}\label{figcrs4}
\end{subfigure}
\caption{Consider the request graph depicted in Figure~\ref{figcrs1}. The graph in Figure~\ref{figcrs2} depicts a solution that satisfies all the requests with a budget of six (temporal) edges. For example, request $(f,d)$ is satisfied by the journey $(f,e,b,d)$. The graph depicted in Figure~\ref{figcrs3} uses only five edges but is not a solution because there is no journey from $b$ to $d$ although it is requested. Figure~\ref{figcrs4} depicts a solution with five edges (and no solution with less edges exists).} 
\label{fig:crs}
\end{figure}

In \cite{minCRS}, the authors generalize the gossip problem by considering a set of participants and a set of requests that indicate who needs to learn whose information. 
The problem is to determine, given an integer $k$, whether there exists a temporal graph with at most $k$ temporal edges that satisfies all the requests. They call this problem Connectivity Request Satisfaction, or CRS. The problem also has a directed version called DCRS, where we want to satisfy the set of requests with a directed temporal graph with at most $k$ temporal arcs.
Note that a request is an ordered pair of participants and the input of the problem is thus semantically equivalent to a directed graph called the request graph (plus the integer $k$). 
The gossip problem is therefore the minimization version of our problem where the request graph is a complete digraph, but the problem can often be solved with much fewer than $2n-4$ edges or $2n-2$ arcs when the request graph is sparser. On the other hand, we know that a solution always requires at least $n-\mathrm{cc}$ edges, where $\mathrm{cc}$ is the number of weakly connected components of the request graph, since this is the number of edges required to satisfy all the requests with a static graph (one needs at least a spanning tree in every component of the request graph). Note that the input of the problem is always a directed graph (the request graph) and the difference between the undirected and directed cases is whether the temporal graph we output is directed or not. This paper mainly deals with undirected CRS, which is illustrated in Figure \ref{fig:crs}.

Connectivity in temporal graphs raises many very deep problems and is at the core of a rich literature. Indeed, reachability in a graph is the existence of a path from a vertex $u$ to a vertex $v$. In static (\textit{i.e.} non-temporal) graphs, it is always transitive, and if the graph is undirected, reachability is also symmetric, which allows defining (strongly) connected components. However, none of those properties hold in temporal graphs, even if they are undirected. The reachability graph corresponding to a temporal graph is a static directed graph where an arc from $u$ to $v$ means that there exists a journey from $u$ to $v$ in the temporal graph. Thus, the CRS problem is to design a temporal graph with at most $k$ temporal edges whose reachability graph is a supergraph of the input request graph.

Examples of other closely related notions include spanners, introduced in \cite{Kempe}, which are subgraphs of temporally connected temporal graphs that maintain connectivity with as few edges as possible. Another example is the study of minimally temporally connected temporal graphs, where the removal of any edge will disconnect the graph. Minimally temporally connected temporal graphs can have many more than $2n-4$ edges, and even $\Omega(n^2)$ edges. This is trivial when edges may have the same time label, but it still holds when all the edges have different time labels, as proved in \cite{axiotis}. The authors of \cite{TCA} consider the opposite problem, where we are given a temporal graph that is not temporally connected and we want to make it temporally connected by adding as few edges as possible. They even consider a variant that does not aim at making the graph temporally connected but simply at satisfying a set of requests. The minimization version of CRS can thus be seen as the case where we start from a graph with no edges. In \cite{pigeons}, the authors introduce a problem they call \textsc{Multihop}-\raisebox{-0.5ex}{\includegraphics[height=2.9ex]{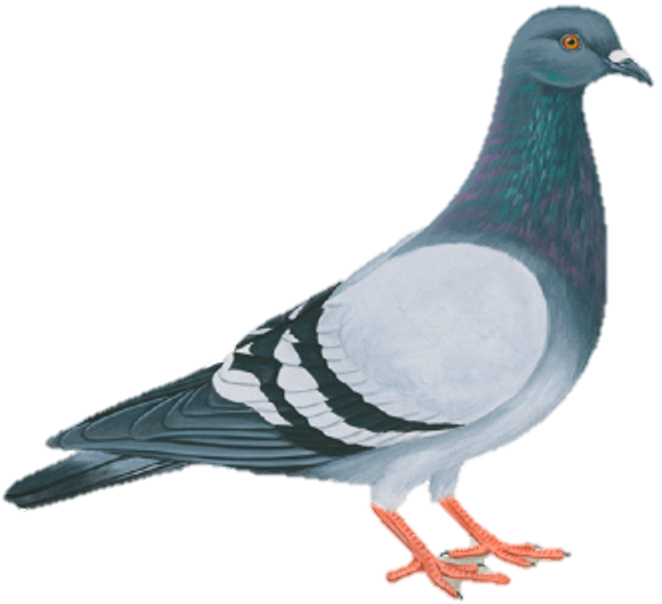}}, which is applied to Internet protocols and is actually equivalent to the minimization version of the directed case DCRS. Finally, in 
\cite{Nils}, the authors study the problem of deciding whether a given directed graph is the reachability graph of a temporal graph. Their problem is thus to design a temporal graph whose reachability graph is exactly the directed graph given as input (while CRS tries to build a supergraph) without any restrictions on the number of temporal edges. 

In \cite{minCRS}, the authors prove that the optimal number of arcs required for the minimization version of DCRS is $n-\mathrm{cc}+\mathrm{dfvs}$, where $\mathrm{cc}$ is the number of weakly connected components of the request graph and $\mathrm{dfvs}$ is the size of a minimum directed feedback vertex set (a set of vertices whose removal makes the graph acyclic). Since the feedback vertex set problem is NP-complete, this proves the NP-hardness of the minimization version of DCRS, but for any fixed $k$, one can decide in polynomial time whether a feedback vertex set of size $k$ — and thus a solution of DCRS with $n-cc+k$ arcs — exists. 
In the undirected case, the authors of \cite{minCRS} provide a polynomial-time algorithm to determine whether a solution with $n-1$ temporal edges exists when the request graph is strongly connected. The computational complexity of the problem was left as an open problem, in the general case as well as in the case where the budget is $n-1$ (when the request graph is weakly but not strongly connected).  

In this paper, our contribution is threefold. First, we prove (Section \ref{sec:simple}) a structural result stating that every YES-instance of CRS admits a simple optimal solution, \textit{i.e.} a solution with at most one temporal edge between any given two vertices. This was another open question in \cite{minCRS}. More precisely, we provide a polynomial-time algorithm that transforms any (non-simple) solution into a simple one without losing any reachability between vertices.  

Second, we settle in Section~\ref{sec:n-1} the complexity of  CRS: we prove that it is NP-complete, and that this is the case even when the budget is  $n-1$ (or $n-\mathrm{cc}$ if the request graph is not connected). Besides solving open questions in \cite{minCRS}, this result is interesting in two ways: first, it exhibits a difference, for budget $n-1$, between the case where the request graph is strongly connected (polynomial-time solvable) and the case where it is only weakly connected (NP-hard). This distinction is uncommon. Second, it highlights a difference between CRS (undirected case) and DCRS (directed case), the latter being trivial for budget $n - cc$ and polynomial-time solvable for budget $n-cc+k$. This tends to confirm the intuition that the undirected case is harder to handle than the directed one. Temporality induces orientation on paths of two edges or more in both cases (even with undirected edges the time labels allow at most one direction), but paths of length one can be used both ways in the undirected case, and this is difficult to exploit.

The third contribution, given in Section~\ref{sec:2n-4}, is related to the gossip problem. As already mentioned, it is known that $2n-4$ temporal edges are sufficient to (temporally) connect $n$ vertices. We consider the question whether $2n-4$ edges are necessary: which are the request graphs for which a budget of $2n-5$ is sufficient, which are the request graphs for which it is not? We answer this question by providing a characterization of request graphs for which $2n-4$ temporal edges are necessary. This characterization, based on some patterns of the missing arcs in the request graph, is moreover checkable in polynomial time.

\section{Preliminaries}

For consistency, we follow the same notation as~\cite{minCRS}. In the following, we let $\mathbb{N}^\star=\{1,2,\ldots\}$ denote the set of positive integers.

\subsection{Temporal graphs}

A \textit{temporal graph} is a pair $\G=(V,\E)$ where $V$ is the vertex set of $\G$ and $\E$ is a set of distinct temporal edges. A temporal edge $e\in\E$ is a pair $(\{u,v\},t)$ where $u,v\in V$ are the (distinct) \textit{endpoints} of $e$ and $t\in \mathbb{N}^\star$ is called the \textit{appearance time} or the (\textit{time}) \textit{label} of $e$. Note that in the proofs, we sometimes consider temporal graphs with labels in $\mathbb{R}$ for simplicity, which can be transformed to equivalent temporal graphs (in terms of reachability) with labels only in $\mathbb{N}^\star$ by shifting the labels. 
We say that a temporal graph $\G=(V,\E)$ is \textit{simple} if for any two vertices $u,v\in V$, there is at most one time label on the edge $\{u,v\}$, that is, there is at most one temporal edge in $\E$ whose endpoints are $u$ and $v$. A temporal graph is \textit{proper} if no two temporal edges sharing an endpoint have the same appearance time. 

The \textit{snapshot at time $t$} of a temporal graph $\G$ is the (static) undirected graph $G_t=(V,E_t)$ where $E_t$ is the set of temporal edges with appearance time $t$. The \textit{footprint} of $\G$, denoted $\G_\downarrow$, is the (static) undirected graph containing all edges of all the snapshots, that is $\G_\downarrow=(V,\{\{u,v\}\:|\:(\{u,v\},t)\in\E\})$. 

A \textit{journey} from $u$ to $v$ in a temporal graph $\G$ is a sequence of triples $$(u_0,u_1,t_0),(u_1,u_2,t_1),\dotsc,(u_{k-1},u_k,t_{k-1})$$ where $u_0=u$, $u_k=v$, $(\{u_i,u_{i+1}\},t_i)$ is a temporal edge of $\G$ and $t_i< t_{i+1}$. 
We say that the journey has \textit{departure time} $t_0$ and \textit{arrival time} $t_{k-1}$. 
Such a journey can also be written as the sequence of vertices $(u_0,\dots,u_k)$ together with the sequence of times $(t_0,\dots,t_{k-1})$. 
Note that this definition matches the classical strict setting where the sequence of times must be strictly increasing. As discussed in~\cite{minCRS}, the problem we consider becomes trivial in the non-strict setting, where the time sequence is only required to be non-decreasing. 

We say that a vertex $v$ is \textit{reachable} from $u$ if there exists a journey from $u$ to $v$. We define the \textit{reachability graph} $\R(\G)$ of $\G=(V,\E)$ to be the directed graph on the same vertex set $V$ that includes the arc $(u,v)$ if and only if $v$ is reachable from $u$ in $\G$. 

\subsection{Problem definition}

We give here the formal definition of the problem we study, which was introduced in~\cite{minCRS}. 

\prob{\CRS (CRS)}{A static digraph $R=(V,A)$, and an integer $k$.}{Is there a temporal graph $\G=(V,\E)$ with at most $k$ temporal edges such that, for all arcs $(v_i,v_j)\in A$, $v_j$ is reachable from $v_i$ in $\G$?}

In other words, the goal is to find a temporal graph with at most $k$ temporal edges such that its reachability graph contains all arcs in $R$ (and potentially others). The static digraph $R$ given as input is called the \textit{request graph}. 

\section{A single label per edge is expressive enough for CRS} \label{sec:simple}

We start with our first result, namely the proof that every YES-instance of~\CRS also has a realization with only one time label per edge.\footnote{
                During the finalization of this paper, we became aware of a recent independent proof of~\Cref{thm:simpleIsEnough}~\cite{LinhLe}.
                }
This is in stark contrast to the fact that multiple labels per edge are strictly more expressive than a single one, when it comes to \emph{exactly} realizing a given directed graph as the reachability graph~\cite{CCS24,D25}.

\newcommand{\proofReachAfterMerge}{
\begin{claimproof}
First, consider an arc~$(x,y)\in R$ such that~$v\notin \{x,y\}$.
If this arc was realized by some journey that did not traverse any of the temporal edges between~$u$ and~$v$, then in~$\G^*$ there is a journey from~$x$ to~$y$ that may now go over~$u$ instead of~$v$.
        Thus there is a journey in~$\G^*$ from~$x$ to~$y$.
Otherwise, if this arc was realized and every journey from~$x$ to~$y$ traverses some temporal edge $(\{u,v\},t)$ between~$u$ and~$v$ in~$\G$, then in~$\G^*$ there still is essentially the same journey from~$x$ to~$y$, except with $v$ removed from the sequence of vertices of the journey and with $t$ removed from the sequence of times of the journey.

It thus remains to show that~$\R(\G^*)$ contains all the arcs of~$\{(x,u) \mid (x,v) \in R, x\notin \{u,v\}\} \cup \{(u,x) \mid (v,x) \in R, x\notin \{u,v\}\}$.
Let~$x$ be a vertex of~$V\setminus \{u,v\}$.
If~$(v,x)\in R$, then there is a journey from~$v$ to~$x$ in~$\G$. Take such a journey with the sequence of vertices $(v,u_1,\ldots,u_k=x)$ such that $u_i\neq v$ and the associated sequence of times $(t_0,\ldots,t_{k-1})$. By definition of~$\G^*$, the sequence of vertices $(u,u_1,\ldots,u_k)$ with the same sequence of times is a valid journey from $u$ to $x$ in~$\G^*$ (if $u_1=u$, simply consider the journey $(u,u_2,\ldots,u_k)$ with the sequence of times $(t_1,\ldots,t_{k-1})$).
Thus, $(u,x)\in \R(\G^*)$.
If~$(x,v)\in R$, then we can similarly show that~$(x,u)\in \R(\G^*)$.
\end{claimproof}
}

\begin{figure}\centering

\scalebox{.6}{

\begin{tikzpicture}[scale=.7]

\begin{pgfonlayer}{background}
\draw[rounded corners, fill=black!10] (-3.5, 3.5) rectangle (14.5, -12.5) {};

\end{pgfonlayer} 

\tikzstyle{knoten}=[circle,fill=white,draw=black,minimum height=6pt,minimum width=6pt,inner sep=5pt]

\begin{scope}[xshift=0]
\node (aaaa) at (-2.5,2.5) {\Large $\G$};

\node[knoten] (u) at (0,0) {$u$};
\node[knoten] (v) at (2.5,0) {$v$};
\node[knoten] (w) at (0,-2.5) {$w$};
\node[knoten] (a) at (-2.5,-2.5) {$a$};
\node[knoten] (b) at (2.5,-2.5) {$b$};
\node[knoten] (c) at (0,2.5) {$c$};

\draw[thick] (a) edge[bend right=0] node[fill=white]{$1$} (w);
\draw[thick] (u) edge[bend right=0] node[fill=white]{$3$} (w);
\draw[thick] (u) edge[bend right=0] node[fill=white]{$1,4$} (v);
\draw[thick] (u) edge[bend right=0] node[fill=white]{$2$} (c);
\draw[thick] (v) edge[bend right=0] node[fill=white]{$5$} (c);
\draw[thick] (v) edge[bend right=0] node[fill=white]{$2$} (b);

\end{scope}

\begin{scope}[xshift=10cm]

\node (aaaa) at (-2.5,2.5) {\Large $\G'$};

\node[knoten] (u) at (0,0) {$u$};
\node[knoten] (v) at (2.5,0) {$v$};
\node[knoten] (w) at (0,-2.5) {$w$};
\node[knoten] (a) at (-2.5,-2.5) {$a$};
\node[knoten] (b) at (2.5,-2.5) {$b$};
\node[knoten] (c) at (0,2.5) {$c$};

\draw[thick] (a) edge[bend right=0] node[fill=white]{$1$} (w);
\draw[thick] (u) edge[bend right=0] node[fill=white]{$3$} (w);
\draw[thick] (u) edge[bend right=0] node[fill=white]{$-1$} (v);
\draw[thick] (u) edge[bend right=0] node[fill=white]{$0$} (c);
\draw[thick] (u) edge[bend right=0] node[fill=white,pos=0.8]{$2$} (b);
\draw[thick] (w) edge[bend right=-40] node[fill=white]{$4$} (c);
\draw[thick] (v) edge[bend right=0] node[fill=white,pos=0.2]{$5$} (w);

		\node (a3) at (0,-4.5) {\LARGE $\ \upsquigarrow{~\text{reintroduce }v}$};
\end{scope}

\begin{scope}[yshift = -9cm]

\begin{scope}[xshift=0]
\node (aaaa) at (-2.5,2.5) {\Large $\G^*$};

\node[knoten] (u) at (0,0) {$u$};
\node[knoten] (v) at (u) {$u$};
\node[knoten] (w) at (0,-2.5) {$w$};
\node[knoten] (a) at (-2.5,-2.5) {$a$};
\node[knoten] (b) at (2.5,-2.5) {$b$};
\node[knoten] (c) at (0,2.5) {$c$};

\draw[thick] (a) edge[bend right=0] node[fill=white]{$1$} (w);
\draw[thick] (u) edge[bend right=0] node[fill=white]{$3$} (w);
\draw[thick] (v) edge[bend right=0] node[fill=white]{$2,5$} (c);
\draw[thick] (v) edge[bend right=0] node[fill=white]{$2$} (b);

\end{scope}

		\node (a3) at (5,0) {\LARGE $\xsquigarrow{\text{induction hypothesis}}$};

\begin{scope}[xshift=10cm]
\node (aaaa) at (-2.5,2.5) {\Large $\widehat{\G}$};

\node[knoten] (u) at (0,0) {$u$};
\node[knoten] (v) at (u) {$u$};
\node[knoten] (w) at (0,-2.5) {$w$};
\node[knoten] (a) at (-2.5,-2.5) {$a$};
\node[knoten] (b) at (2.5,-2.5) {$b$};
\node[knoten] (c) at (0,2.5) {$c$};

\draw[thick] (a) edge[bend right=0] node[fill=white]{$1$} (w);
\draw[thick] (u) edge[bend right=0] node[fill=white]{$3$} (w);
\draw[thick] (w) edge[bend right=-40] node[fill=white]{$4$} (c);
\draw[thick] (v) edge[bend right=0] node[fill=white]{$0$} (c);
\draw[thick] (v) edge[bend right=0] node[fill=white]{$2$} (b);

		\node (a3) at (0,-4.7) {\LARGE $\ \upsquigarrow{~\text{reintroduce }c}$};
\end{scope}

		\node (a3) at (0,-4.7) {\LARGE $\ \downsquigarrow{~\text{merge }c\text{ into } u}$};

\end{scope}

		\node (a3) at (0,-4.5) {\LARGE $\ \downsquigarrow{~\text{merge }v\text{ into } u}$};

\begin{scope}[yshift = -16cm]

\begin{scope}[xshift=0]
\node[knoten] (u) at (0,0) {$u$};
\node[knoten] (v) at (u) {$u$};
\node[knoten] (w) at (0,-2.5) {$w$};
\node[knoten] (a) at (-2.5,-2.5) {$a$};
\node[knoten] (b) at (2.5,-2.5) {$b$};

\draw[thick] (a) edge[bend right=0] node[fill=white]{$1$} (w);
\draw[thick] (u) edge[bend right=0] node[fill=white]{$3$} (w);
\draw[thick] (v) edge[bend right=0] node[fill=white]{$2$} (b);
\end{scope}

		\node (a3) at (5,-1) {\LARGE $\xsquigarrow{\text{already simple}}$};

\begin{scope}[xshift=10cm]

\node[knoten] (u) at (0,0) {$u$};
\node[knoten] (v) at (u) {$u$};
\node[knoten] (w) at (0,-2.5) {$w$};
\node[knoten] (a) at (-2.5,-2.5) {$a$};
\node[knoten] (b) at (2.5,-2.5) {$b$};

\draw[thick] (a) edge[bend right=0] node[fill=white]{$1$} (w);
\draw[thick] (u) edge[bend right=0] node[fill=white]{$3$} (w);
\draw[thick] (v) edge[bend right=0] node[fill=white]{$2$} (b);
\end{scope}

\end{scope}

\end{tikzpicture}
}

\caption{An example of the temporal graph transformations discussed in the induction step of the proof of~\Cref{thm:simpleIsEnough}.
The lower two temporal graphs show how the recursion continues, that is, how $\widehat{\G}$ is obtained from~$\G^*$.}
\label{fig:exampleSimple}
\end{figure}
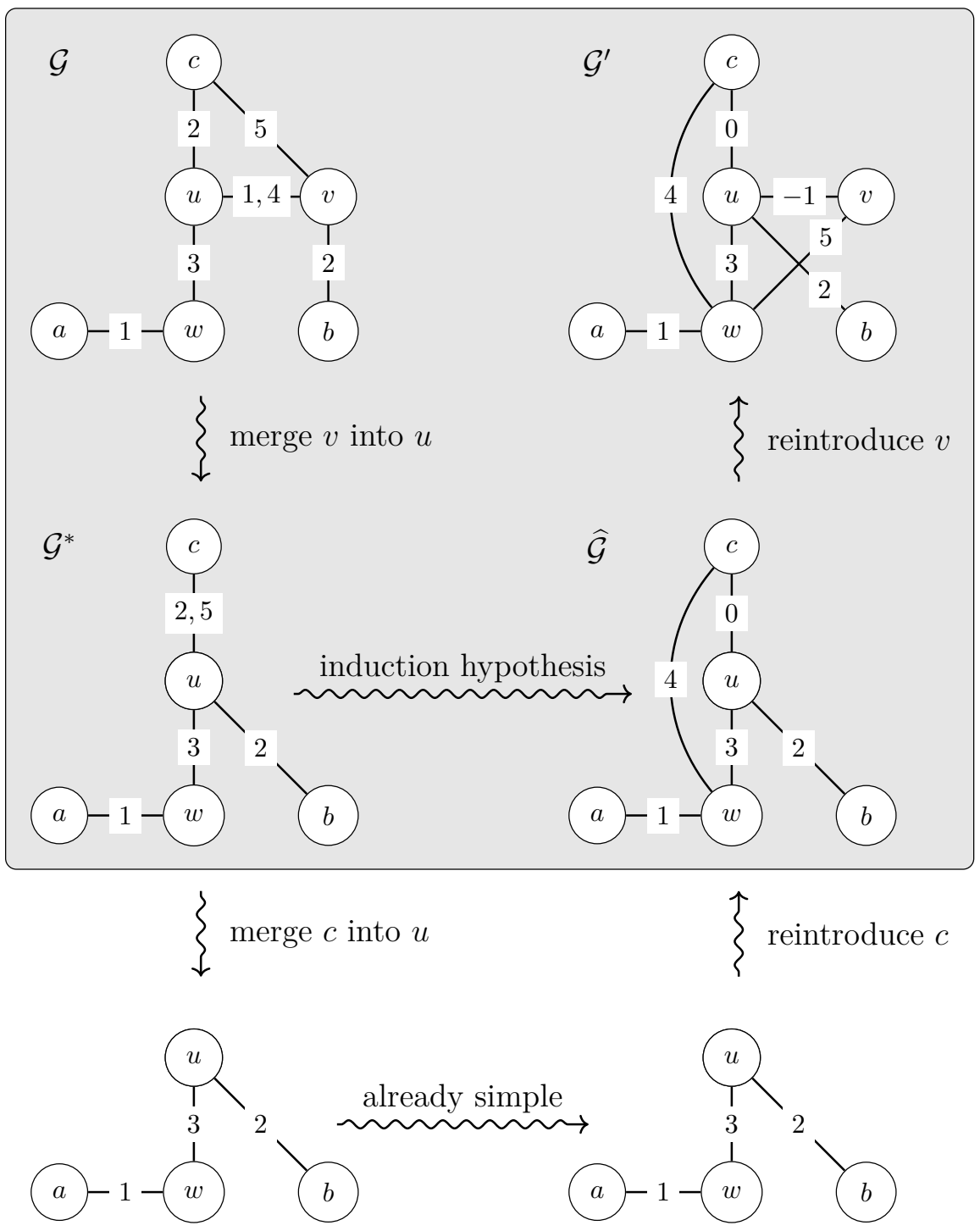

\begin{theorem}\label{thm:simpleIsEnough}
Let~$\G$ be a temporal graph.
Then there is a simple temporal graph~$\G'$ with at most as many temporal edges as~$\G$, such that~$\R(\G)$ is a subgraph of~$\R(\G')$.
\end{theorem}
\begin{proof}
Note that the statement is trivial if~$\G$ is already a simple temporal graph.
        So in the following, we assume that there is at least one pair of vertices $\{u,v\}$ in~$\G$ for which there are at least two temporal edges with endpoints $u,v$.
So, in particular, $\G$ has at least two temporal edges.
We prove the statement via induction on the number of vertices of~$\G$.

For the base case, consider~$\G$ having at most two vertices.
Since we assume that $\G$ has at least two temporal edges, this implies that~$\G$ has a clique as its footprint. Then any of the temporal edges already ensures all-pairs reachability.

For the inductive step, assume that the statement of the theorem holds for all temporal graphs with at most~$n$ vertices.
We show that the statement also holds for each temporal graph~$\G = (V, \mE)$ with~$n+1$ vertices.
(See~\Cref{fig:exampleSimple} for an illustration.)
Again, if $\G$ is a simple temporal graph, then setting~$\G' = \G$ clearly fulfills the statement.
        So assume that there is at least one pair of vertices $\{u,v\}$ in~$\G$ for which there are at least two temporal edges with endpoints $u,v$.
Moreover, we can assume that the footprint of~$\G$ is connected, as otherwise, we can simply apply the inductive hypothesis to each of the connected components of the footprint of~$\G$; the union of the results is a simple temporal graph with at most as many temporal edges and with (at least) the same reachability relation. 
Let~$R = \R(\G)$ be the reachability graph of~$\G$.
Now consider the temporal graph~$\G^*$ obtained by removing~$v$ and `bending' all temporal edges incident with~$v$ towards~$u$ (while omitting the resulting self-loops on~$u$).
That is, $\G^* = (V^*,\mE^*)$ has vertices~$V^* = V \setminus \{v\}$ and temporal edges~$\mE^* := \{(\{x,y\},t) \in \mE \mid v\notin \{x,y\}\} \cup \{(\{x,u\},t) \mid (\{x,v\},t)\in \mE, x\notin \{u,v\}\}$.
Note that~$\G^*$ has at least two fewer temporal edges than~$\G$, since we removed the (at least) two temporal edges between~$u$ and~$v$.

We observe the following about the reachability in~$\G^*$.

\begin{claim}

\label{claim:reachAfterMerge}
$\R(\G^*)$ contains (i)~at least all arcs of~$R$ that do not involve~$v$, and (ii)~all of~$\{(x,u) \mid (x,v) \in R, x\notin \{u,v\}\} \cup \{(u,x) \mid (v,x) \in R, x\notin \{u,v\}\}$, that is, each vertex~$x$ that could reach (could be reached by) $v$ in~$\G$ can reach (can be reached by) $u$ in~$\G^*$.
\end{claim}

\proofReachAfterMerge

Since~$\G^*$ has strictly fewer vertices than~$\G$, the induction hypothesis implies that there is a simple temporal graph~$\widehat{\G}$ with at most as many temporal edges as~$\G^*$ and for which~$\R(\G^*)$ is a subgraph of~$\R(\widehat{\G})$.
We can assume without loss of generality that~$\widehat{\G}$ is a proper temporal graph, as changing time labels of adjacent equally-labeled temporal edges by a small~$\varepsilon$ can never destroy any reachability.
Let~$\widehat{R} = \R(\widehat{\G})$.

We now define a simple temporal graph~$\G'$ with at most as many temporal edges as~$\G$, such that~$\R(\G)$ is a subgraph of~$\R(\G')$.
To this end, we reintroduce the vertex~$v$ with two new incident temporal edges.
Let~$t_{\min}$ (resp. $t_{\max}$) be any time label that is strictly smaller (resp. strictly larger) than all time labels assigned by~$\widehat{\G}$.
        Moreover, let $\{u,w\}$ be the edge with the largest time label among the temporal edges incident with~$u$ in~$\widehat{\G}$.
Such an edge exists, as we assume that~$\G$ has at least three vertices and has a connected footprint.
Furthermore, $w$ is unique, as we assume that~$\widehat{\G}$ is a proper temporal graph.
We obtain~$\G'$ by adding vertex~$v$ to~$\widehat{\G}$ together with the two temporal edges~$(\{u,v\},t_{\min})$ and~$(\{v,w\},t_{\max})$.
This ensures that in~$R' = \R(\G')$, $u$ is \emph{dominated} by~$v$, that is, for each~$x\notin \{u,v\}$, 
\begin{itemize}
\item $(u,x)\in R' \Rightarrow (v,x)\in R'$ and
\item $(x,u)\in R' \Rightarrow (x,v)\in R'$.
\end{itemize}
This holds, since~$v$ can reach~$u$ very early (at time~$t_{\min}$) and follow along any outgoing journey of~$u$ from~$\widehat{\G}$, and each journey in~$\widehat{\G}$ that reaches~$u$ can be extended or shortened to end in~$w$ and then follow the edge towards~$v$ very late (at time~$t_{\max}$).
The latter holds, since the temporal edge between~$u$ and~$w$ is the one with the largest label incident with~$u$.
Clearly, $\G'$ is a simple temporal graph with at most as many temporal edges as~$\G$, since~$\widehat{\G}$ has at least two fewer edges than~$\G$, and~$\G'$ has two more edges than~$\widehat{\G}$.
It thus remains to show that~$R$ is a subgraph of~$R'$.

Due to the property that~$u$ is dominated by~$v$ in~$R'$ (and there is a temporal edge between~$u$ and~$v$ in~$\G'$), it suffices to show that~$\R(\widehat{\G})$ contains (at least) all arcs of~$R$ that do not involve~$v$, together with all arcs of~$\{(x,u) \mid (x,v) \in R, x\notin \{u,v\}\} \cup \{(u,x) \mid (v,x) \in R, x\notin \{u,v\}\}$.
The latter holds, since~$\R(\G^*)$ contains all these arcs due to~\Cref{claim:reachAfterMerge}, and~$\R(\G^*)$ is a subgraph of~$\widehat{R}$.

We conclude that for every temporal graph~$\G$, there is a simple temporal graph~$\G'$ with at most as many temporal edges as~$\G$, such that~$\R(\G)$ is a subgraph of~$\R(\G')$.
\end{proof}

Observe that the operations in the above proof can be implemented in polynomial time. 

\begin{corollary}
Given a temporal graph~$\G$ with $m$ temporal edges, one can construct in polynomial time a simple temporal graph~$\G'$ with at most~$m$ temporal edges, such that $\R(\G)$ is a subgraph of~$\R(\G')$.
Moreover, if the footprint of~$\G$ is planar, then the produced temporal graph~$\G'$ also has a planar footprint.
\end{corollary}

The result about the preservation of planarity follows from the fact that in the inductive step, one adds a vertex connected to the endpoints of an existing edge, which allows preservation of planarity.

\section{Determining the existence of a tree solution for CRS is NP-complete}\label{sec:n-1}

As mentioned in the introduction, any temporal graph that satisfies all the requests of a (weakly) connected request graph needs at least $n-1$ temporal edges.
In~\cite{minCRS}, it is shown that determining whether such a solution with $k=n-1$ temporal edges exists is polynomial-time solvable if the request graph is {\it strongly} connected. The complexity of the problem in the general case is left as an open question. Interestingly, we show here that \CRS is NP-complete, and that this holds even for $k=n-1$ (for a weakly connected request graph). This provides a surprising separation between weak and strong connectivity of the request graph. It also makes a clear distinction between CRS and its directed version DCRS, which is polynomial-time solvable in the case $k=n-1$.  

\begin{theorem}\label{hardness}
\CRS is NP-complete for budget~$k=n-1$ on (weakly) connected request graphs. 
\end{theorem}
\begin{proof}
        Membership in NP is trivial. For hardness, let us consider the following problem called \NB, shown to be NP-hard in \cite{Opatrny79,GuttmannM06}:

\prob{\NB}{A set $S$ of $n$ elements, and a set $\mathcal{T}$ of $m$ triples $t_1,\dots,t_m$ of elements of $S$.}{Is there a linear order $\sigma$ on the elements of $S$ such that, for every triple\footnote{We write a triple $t$ as $(b,\{a,c\})$ to highlight the role of $b$ and the symmetry between $a$ and $c$.} $t=(b,\{a,c\})$, $b$ is \emph{not} between $a$ and $c$ in $\sigma$.}

        We reduce \NB to CRS. Let $(S,\mathcal{T})$ be an instance of \NB. We consider the request graph $R=(V,A)$ built as follows (see Figure~\ref{fig:requestgraph} for an illustration):
\begin{itemize}
    \item $V$ contains a vertex $s$, a vertex $a$ for each $a\in S$, and five vertices $(b_j,x_j,y_j,w_j,z_j)$ for each triple $t_j=(b,\{a,c\})$ in $\mathcal{T}$.
    \item For every $a\in S$ we have the requests $(a,s)$ and $(s,a)$.
    \item For every triple $t_j=(b,\{a,c\})$, we have the following requests: $(b_j,b)$ and $(b,b_j)$, $(x_j,a),(x_j,b_j)$, $(a,y_j)$, $(b_j,y_j)$, $(w_j,c),(w_j,b_j)$, $(c,z_j)$, $(b_j,z_j)$.  
\end{itemize}
    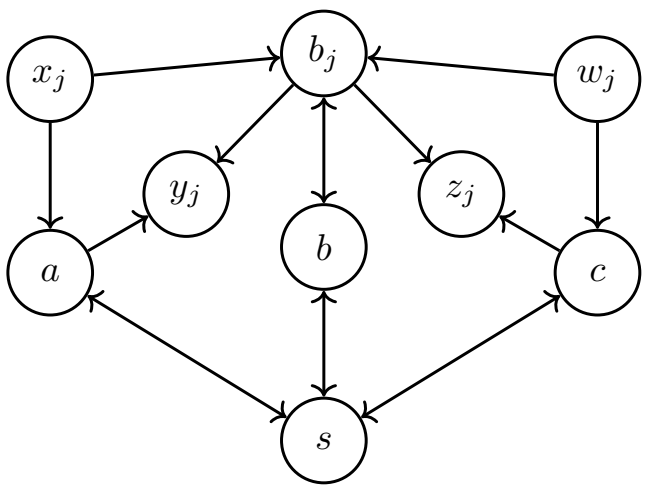
\begin{figure}[!ht]
      \centering
      \scalebox{.7}{
        \begin{tikzpicture}[node distance={20mm}, thick, main/.style = {circle,fill=white,draw=black, minimum size=0.8cm}]
          \node[main] (s) [] {$s$};
          \node[main] (b) [above = 1cm of s] {$b$};
          \node[main] (a) [above left= 1cm and 2cm of s] {$a$};
          \node[main] (c) [above right = 1cm and 2cm of s] {$c$};
          \node[main] (bj) [above = 1cm of b] {$b_j$};
          \node[main] (xj) [above = 1cm of a] {$x_j$};
          \node[main] (yj) [below right = 0.5cm and 0.7cm of xj] {$y_j$};
          \node[main] (wj) [above = 1cm of c] {$w_j$};
          \node[main] (zj) [below left = 0.5cm and 0.7cm of wj] {$z_j$};
          \draw[<->] (s) -- (a);
          \draw[<->] (s) -- (b);
          \draw[<->] (s) -- (c);
          \draw[<->] (b) -- (bj);
          \draw[->] (a) -- (yj);
          \draw[->] (bj) -- (yj);
          \draw[->] (xj) -- (a);
          \draw[->] (xj) -- (bj);
          \draw[->] (c) -- (zj);
          \draw[->] (bj) -- (zj);
          \draw[->] (wj) -- (c);
          \draw[->] (wj) -- (bj);
        \end{tikzpicture}
        }
      \caption{Request graph corresponding to 3 elements $a,b,c$ and one triple $t_j=(b,\{a,c\})$}
      \label{fig:requestgraph}
    \end{figure}

        We claim that the answer to the instance of \NB is yes if and only if there exists a tree solution for CRS on the request graph $R$, \textit{i.e.} a solution with $|V|-1$ temporal edges. Note that, as shown in \cite{minCRS}, if the request graph contains two requests $(u,v)$ and $(v,u)$, then the edge $\{u,v\}$ must be present in any tree solution (it is called a forced edge). The edges $\{a,s\}$, $a\in S$ are forced in any tree solution, as well as edges $\{b,b_j\}$ for any triple $t_j=(b,\{a,c\})$.

Let us first suppose that there is an order $\sigma$ such that, for any triple $t_j=(b,\{a,c\})$, $b$ is not between $a$ and $c$. Then we build the following tree solution (see Figure~\ref{fig:solution} for an illustration):
\begin{itemize}
    \item We put label $i$ on edge $\{s,a\}$ if $a$ is in position $i$ in the order $\sigma$ ($\{s,a\}$ receives label 1 if $a$ is the first (smallest) element in $\sigma$, \dots).
    \item For a triple $(b,\{a,c\})$ where $b$ is greater than $a$ and $c$ (as in the left part of Figure~\ref{fig:solution}): we label edge $\{b,b_j\}$ by $n+1$, we put edges $\{x_j,a\}$ and $\{w_j,c\}$ and label them both by $0$, and we put edges $\{y_j,b_j\}$ and $\{z_j,b_j\}$ and label them both by $n+2$.
    \item Symmetrically, for a triple $(b,\{a,c\})$ where $b$ is less than both $a$ and $c$ (as in the right part of Figure~\ref{fig:solution}): we label edge $\{b,b_j\}$ by $0$, we put edges $\{x_j,b_j\}$ and $\{w_j,b_j\}$ both with label -1, and we put edges $\{y_j,a\}$ and $\{z_j,c\}$ both with label $n+1$.
\end{itemize}
It is easy to see that all requests corresponding to forced edges are satisfied. For a triple $(b,\{a,c\})$ where $b$ is greater than both $a$ and $c$ (as in Figure~\ref{fig:solution} left part): the journey $(x_j,a,s,b,b_j,y_j)$ satisfies all the requests involving $x_j$ or $y_j$, and similarly the journey $(w_j,c,s,b,b_j,z_j)$ satisfies all the requests involving $w_j$ or $z_j$. The other case, when $b$ is less than both $a$ and $c$, is symmetric: journeys $(x_j,b_j,b,s,a,y_j)$ and $(w_j,b_j,b,s,c,z_j)$ satisfy all the requests involving $x_j$, $y_j$, $w_j$, or $z_j$.

    \begin{figure}[!ht]
      \centering
      \scalebox{.7}{
        \begin{tikzpicture}[node distance={20mm}, thick, main/.style = {circle,fill=white,draw=black, minimum height=6pt,minimum width=6pt}]
          \node[main] (s) [] {$s$};
          \node[main] (b) [above = 1cm of s] {$b$};
          \node[main] (a) [above left= 1cm and 2cm of s] {$a$};
          \node[main] (c) [above right = 1cm and 2cm of s] {$c$};
          \node[main] (bj) [above = 1cm of b] {$b_j$};
          \node[main] (xj) [above = 1cm of a] {$x_j$};
          \node[main] (yj) [below right = 0.5cm and 0.7cm of xj] {$y_j$};
          \node[main] (wj) [above = 1cm of c] {$w_j$};
          \node[main] (zj) [below left = 0.5cm and 0.7cm of wj] {$z_j$};
		  \draw[-] (s) edge[bend right=0] node[fill=white]{$1$} (a);           
          \draw[-] (s) edge[bend right=0] node[fill=white]{$3$} (b);
          \draw[-] (s) edge[bend right=0] node[fill=white]{$2$} (c);
          \draw[-] (b) edge[bend right=0] node[fill=white]{$4$} (bj);
          \draw[-] (bj) edge[bend right=0] node[fill=white]{$5$} (yj);
          \draw[-] (xj) edge[bend right=0] node[fill=white]{$0$} (a);
          \draw[-] (bj) edge[bend right=0] node[fill=white]{$5$} (zj);
          \draw[-] (wj) edge[bend right=0] node[fill=white]{$0$} (c);

          \node[main] (s2) [right = 8.6cm of s] {$s$};
          \node[main] (b2) [above = 1cm of s2] {$b$};
          \node[main] (a2) [above left= 1cm and 2cm of s2] {$a$};
          \node[main] (c2) [above right = 1cm and 2cm of s2] {$c$};
          \node[main] (bj2) [above = 1cm of b2] {$b_j$};
          \node[main] (xj2) [above = 1cm of a2] {$x_j$};
          \node[main] (yj2) [below right = 0.5cm and 0.7cm of xj2] {$y_j$};
          \node[main] (wj2) [above = 1cm of c2] {$w_j$};
          \node[main] (zj2) [below left = 0.5cm and 0.7cm of wj2] {$z_j$};
          \draw[-] (s2) edge[bend right=0] node[fill=white]{$3$} (a2);
          \draw[-] (s2) edge[bend right=0] node[fill=white]{$1$} (b2);
          \draw[-] (s2) edge[bend right=0] node[fill=white]{$2$} (c2);
          \draw[-] (b2) edge[bend right=0] node[fill=white]{$0$} (bj2);
          \draw[-] (bj2) edge[bend right=0] node[fill=white]{$-1$} (xj2);
          \draw[-] (yj2) edge[bend right=0] node[fill=white]{$4$} (a2);
          \draw[-] (bj2) edge[bend right=0] node[fill=white]{$-1$} (wj2);
          \draw[-] (zj2) edge[bend right=0] node[fill=white]{$4$} (c2);
        \end{tikzpicture}
        }
      \caption{Solution for three elements  $a,b,c$ and one triple $t_j=(b,\{a,c\})$, with the order $a<c<b$ (left part) or the order $b<c<a$ (right part), assuming $n=3$.}
      \label{fig:solution}
    \end{figure}
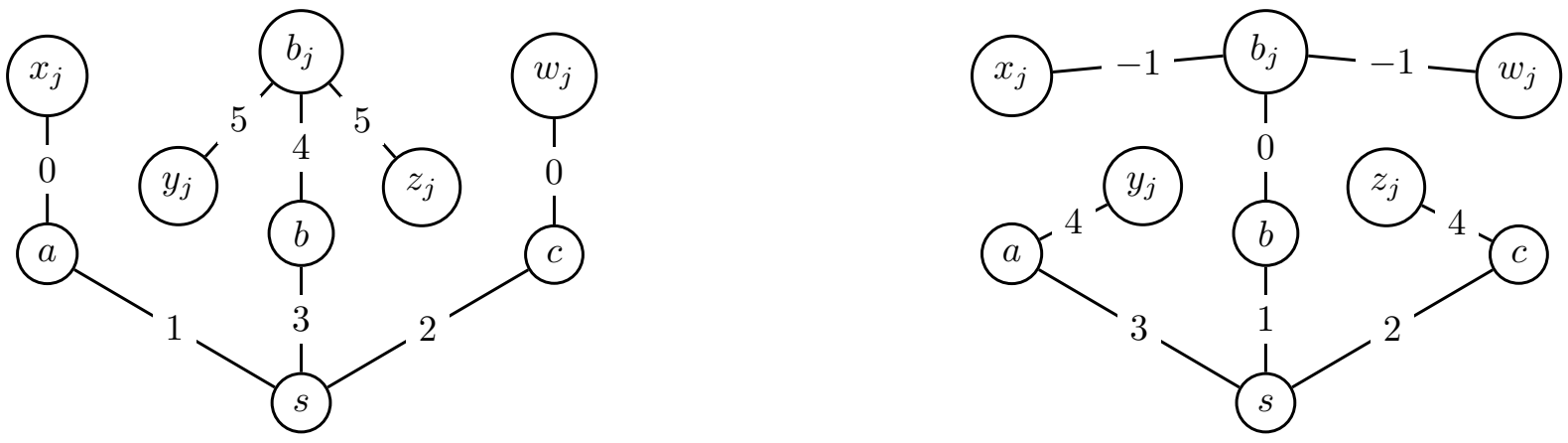

Now, suppose that there is a tree solution for the request graph $R$. We recall that edges $\{a,s\}$, $a\in S$ are forced, as well as edges $\{b_j,b\}$ for all triples $t_j$. We assume without loss of generality that all labels are different, and consider the order $\sigma$ on $S$ where elements $a\in S$ are ordered according to the labels of their edges $\{a,s\}$. We show that this is a feasible order for the instance of \NB. 

To see this, consider a triple $t_j=(b,\{a,c\})$. Let $\alpha$, $\beta$, $\gamma$ and $\beta_j$ be the labels of edges $\{s,a\}$, $\{s,b\}$, $\{s,c\}$, and $\{b,b_j\}$, respectively. Our goal is to show that $\beta$ is not between $\alpha$ and $\gamma$. Suppose first that $\beta_j > \beta$. Then 
    the journeys (in the tree solution) from $b_j$ to $y_j$ and~$z_j$ cannot go through $s$, as this would require them to first go through edge~$\{b_j,b\}$ and then through edge~$\{b,s\}$, which is impossible as~$\beta_j > \beta$.
    Hence, $y_j$ and~$z_j$ must be in the same subtree as $b_j$ if we remove $\{b,s\}$. So the journey from $a$ to $y_j$ must use the subpath $(a,s,b)$, which implies that $\alpha < \beta$.
    Similarly, the journey from $c$ to $z_j$ must use the subpath $(c,s,b)$, which implies that $\gamma < \beta$.
Hence $\alpha<\beta$ and $\gamma<\beta$. The other case, when $\beta_j < \beta$, is symmetric: the requirements from $x_j$ lead to $\beta<\alpha$ and the ones from $w_j$ lead to $\beta<\gamma$, so in that case $\beta$ is less than both $\alpha$ and $\gamma$. 
\end{proof}

We can also extend the hardness to other budgets relative to~$n$ by adding isolated vertices or isolated bidirectional cliques to the request graph and adjusting the budget accordingly.

\begin{lemma}

        \label{crs-most-budgets}
              For each constant~$\varepsilon$ with~$0<\varepsilon<1$ and each~$k \in [n^{\varepsilon}, 2n-n^{\varepsilon}]$, \CRS with budget~$k$ is NP-hard.
\end{lemma}

\newcommand{\proofCRSMostBudgets}{
\begin{proof}
        \label{crs-most-budgets-proofs}
        Like in the proof of~\Cref{thm:simpleIsEnough}, we will use the operation of removing a vertex $u$ together
        with one of its edges $\{u,v\}$ (and all corresponding temporal edges), 
        and `bending' all the other edges to $u$ towards $v$.
        We will call this operation the \emph{contraction} of the edge $\{u,v\}$ towards $v$; 
        we already know that if $p$ could reach $q$ before contraction and $u\notin\{p,q\}$,
        then $p$ can still reach $q$ after contraction.

        Observe that adding an isolated vertex cannot make an infeasible instance of \CRS feasible.
        Indeed, if a request graph $R=(V\cup\{u\}, A)$ with a budget $b$ has a solution $\G$, then
        either $u$ has no edges in $\G$ and can be removed, or $u$ has at least one temporal edge
        $(\{u,v\},t)$ and can be removed via contraction of the edge $\{u,v\}$ towards $v$.
        In both cases we obtain a solution for the request graph $(V,A)$ with the budget $b$.

        Let us now consider the addition of the complete digraph $T$ with $c$ (new) vertices 
        to a weakly connected request 
        graph $R=(V,A)$ on $|V|=n$ vertices. 
        We claim that the disjoint union $R \sqcup T$ with the budget $(n-1)+(2c-4)$ has a solution
        if and only if the original request graph $R$ with the budget $n-1$ has a solution.
        The ``if'' direction follows directly from taking the disjoint union of two solutions.
        For the ``only if'' direction we consider two cases: either the solution has 
        no edges between the two components 
        (and contains a solution for the request graph $R$ with the budget $n-1$),
        or there is at least one temporal edge between a vertex of $T$ and 
        a vertex of $V$.
        In the latter case the reachability graph of the solution is weakly connected,
        and therefore the footprint is connected.
        If for each vertex in $V$ we contract some incident edge towards the other endpoint
        of the edge,
        we remove $n$ vertices and at least $n$ temporal edges,
        and we obtain a temporally connected temporal graph on $c$ vertices.
        The remaining temporal graph has at least $2c-4$ edges, forcing the solution to have
        at least $n + (2c-4)$ edges. This contradiction with the hypothesis of the budget
        $(n-1)+(2c-4)$ rules out the second case and concludes the proof of the ``only if'' direction.

        We now reduce the \CRS problem with a weakly connected request graph $R=(V,A)$ on 
        $|V|=n$ vertices and budget $n-1$ 
        to the \CRS problem with an arbitrary request graph on $N$ vertices and budget $k(N)$,
        for some $N\in poly(n)$.
        Let $N$ be between $(4n)^{1/\varepsilon}$ and $(4n)^{1/\varepsilon}+10$. 
        Then $4n<k<2N-4n$.
        Without loss of generality we can consider $k+(n-1)$ to be even, 
        as we can always add a forced edge to $R$; this might increase $n$ by $1$
        but we will still have  $2n<k<2N-2n$.
        Let $c=\frac{k-(n-1)+4}{2}$. As $k+(n-1)$ is even, $c$ is an integer;
        as $k>2n$, $c$ is positive; as $k<2N-2n$, we have
        $c<\frac{2N-2n-(n-1)+4}{2}<N-n$. 
        Consider the request graph $R'$ that is the disjoint union of
        $R$, a complete digraph with $c$ vertices, and $N-c-n$ isolated vertices.
        Consider the budget $(n-1)+(2c-4)=k$.
        From our previous observations, $R'$ with budget $k$ has a solution
        if and only if $R$ with budget $n-1$ has a solution. 
        This concludes the construction of the reduction.

        As the \CRS problem with a weakly connected request graph and budget $n-1$
        is NP-hard by~\Cref{hardness}, this concludes the proof.
\end{proof}
}

\proofCRSMostBudgets

\section{A characterization for realizable instances with near-complete reachability}\label{sec:2n-4}

In this section, we will present a characterization for YES-instances of \CRS with budget $2n-5$. 
In fact, this characterization will be polynomial-time checkable.
Recall that (for $n\geq 4$) we can ensure temporal connectivity with $2n-4$ temporal edges.
We present the results of this section in a general form 
in the hope that the polynomial-time algorithm will generalize
to a budget of $2n-4-\ell$ (for constant values of~$\ell$).

First, we restate a part of \cite[Theorem 1.1]{Williams2025GreedyG}.
\begin{lemma}\label{lem:numberMissingArcs}
Let~$1\leq\ell < n-3$ and let~$\G$ be a temporal graph with at most~$2n-4-\ell$ temporal edges. Then the reachability graph~$\R(\G)$ is missing at least~$\binom{\ell+2}{2}$ arcs.
\end{lemma}
In particular, a YES-instance of \CRS with budget~$2n-5$ has to miss at least 3 arcs.

\newcommand{\EA}{\mathrm{EA}}
\newcommand{\LD}{\mathrm{LD}}

In the following, for a given proper temporal graph~$\G$ and a vertex~$v$ of~$\G$, let~$\EA_\G(v)$ denote the~\emph{earliest arrival tree from~$v$ in~$\G$}, that is, all those temporal edges~$(e,t)$ of~$\G$ for which some earliest arrival journey from~$v$ to one endpoint of~$e$ has arrival time~$t$. 
Due to the properness of~$\G$, this set of temporal edges forms a tree and has size equal to the number of vertices (distinct from~$v$) that~$v$ can reach in~$\G$.
Similarly, let~$\LD_\G(v)$ denote the~\emph{latest departure tree to~$v$ in~$\G$}, that is, all those temporal edges~$(e,t)$ of~$\G$ for which some latest departure journey from some endpoint of~$e$ to~$v$ starts at time~$t$. 
This set of temporal edges also forms a tree and has size equal to the number of vertices (distinct from~$v$) that can reach~$v$ in~$\G$.
We may omit the subscripts if the temporal graph is clear from the context.

We observe the following.
\begin{lemma}\label{disjoint LD and EA}
Let~$\G$ be a proper temporal graph and let~$x$ and~$y$ be vertices of~$\G$ such that there is no journey from~$x$ to~$y$.
Then, $\EA(x)$ and~$\LD(y)$ are disjoint.
\end{lemma}
\begin{proof}
Assume towards a contradiction that $\EA(x)$ and~$\LD(y)$ are not disjoint.
Let~$(e,t)$ be some temporal edge contained in both sets.
Then, there is a journey from~$x$ that traverses~$e$ at time~$t$ since~$(e,t)\in \EA(x)$.
Similarly, there is a journey that traverses edge~$e$ at time~$t$ and ends in~$y$, since~$(e,t)$ is in~$\LD(y)$.
Consequently, there is a journey from~$x$ to~$y$ in~$\G$, which contradicts the assumption that~$x$ cannot reach~$y$. 
\end{proof}

This lemma will be useful in several places.
In particular, we can derive the following connection between reachability and the degrees in the complement graph of the reachability graph.
Here, for a given directed graph~$R=(V,A)$, we denote by~$\rr = (V, V \times V \setminus (A \cup \{(v,v)\mid v\in V\}))$ the~\emph{complement graph of~$R$}. The \textit{outdegree} (resp. \textit{indegree)} of a vertex $v$ in $R$, denoted $deg^+_R(v)$ (resp. $deg^-_R(v)$), is its number of outgoing (resp. incoming) arcs, that is $deg^+_R(v)=|\{(x,y)\in A\:|\: x=v\}|$ (resp. $deg^-_R(v)=|\{(x,y)\in A\:|\: y=v\}|$). We may omit the subscripts if the directed graph is clear from context.
\begin{lemma}
Let~$\ell\geq 1$ and let~$\G$ be a proper temporal graph with~$2n-4-\ell$ temporal edges.
Moreover, let~$x$ and~$y$ be distinct vertices such that in~$\ol{\R(\G)}$, $\deg^+(x) + \deg^-(y) \leq \ell + 1$.
Then~$x$ can reach~$y$ in~$\G$.
\end{lemma}
\begin{proof}
Let~$R = \R(\G)$ and assume towards a contradiction that~$x$ cannot reach~$y$, that is, $(x,y)\in \rr$.
Due to~\Cref{disjoint LD and EA}, this implies that $\EA(x)$ and~$\LD(y)$ are disjoint.
Let~$p:= \deg^+(x)$ and~$q := \deg^-(y)$.
By assumption, $q+p \leq \ell + 1$.
Moreover, by definition, $\EA(x)$ contains exactly~$n-p-1$ temporal edges and $\LD(y)$ contains exactly~$n-q-1$ temporal edges.
Since both sets are disjoint, we get that~$|\EA(x) \cup \LD(y)| = 2n - p - q - 2 \geq 2n - (\ell+1) - 2 = 2n-3-\ell$.
This contradicts the fact that~$\G$ has~$2n-4-\ell$ temporal edges.
Thus, there is a journey from~$x$ to~$y$.
\end{proof}

Based on this lemma, we obtain the correctness of the following reduction rule for~\CRS.
\begin{rrule}\label{densification rule}
Let~$(R,2n-4-\ell)$ be an instance of~\CRS.
If~$\rr$ contains an arc~$(x,y)$ for which $\deg^+_{\rr}(x) + \deg^-_{\rr}(y) \leq \ell+1$, then add the arc~$(x,y)$ to~$R$.
\end{rrule}

\subsection{The characterization for budget $2n-5$ in terms of small subgraphs of the request graph}

We now move to the case of~$\ell = 1$, that is, to a budget of~$2n-5$.
If we assume that~\Cref{densification rule} is exhaustively applied, we know that for each arc~$(x,y)$ of~$\rr$, $x$ has another outgoing arc in~$\rr$ or~$y$ has another incoming arc in~$\rr$.

We capture this property as follows:
We say that a directed graph~$F$ with vertex set~$\{c,x,y\}$ is an~\emph{out-fork with center~$c$ and leaves~$\{x,y\}$} if~$F$ contains the arcs~$(c,x)$ and~$(c,y)$.
Analogously, $F$ is an~\emph{in-fork with center~$c$ and leaves~$\{x,y\}$} if~$F$ contains the arcs~$(x,c)$ and~$(y,c)$.

Based on the initial discussion, this implies that in an instance~$(R,2n-5)$ for which~\Cref{densification rule} cannot be applied, each arc of~$\rr$ is part of at least one fork in~$\rr$.
Moreover, by the fact that~$\rr$ needs to have at least three arcs in a YES-instance (see \Cref{lem:numberMissingArcs}), $\rr$ has to contain at least two distinct (but not necessarily disjoint) forks.
In the following, we will provide a characterization of YES-instances with budget~$2n-5$ based on subgraphs of~$\rr$ consisting of exactly two distinct forks.

\begin{theorem}\label{characterization}
Let $(R=(V,A),2n-5)$ be an instance of \CRS with~$n = |V| \geq 7$ for which~\Cref{densification rule} cannot be applied.
        Then $(R,2n-5)$ is a YES-instance of~\CRS if and only if~$R$ is missing at least three arcs, and the arcs of~$\rr$ do not induce an in-fork and an out-fork that share both leaves
.
\end{theorem}

\begin{figure}[h]\centering

\scalebox{.77}{
\begin{tikzpicture}[scale=.8]

\tikzstyle{knoten}=[circle,fill=white,draw=black,minimum height=6pt,minimum width=6pt,inner sep=5pt]

\tikzstyle{knoten2}=[circle,fill=white,draw=black,inner sep=3pt]

\begin{scope}[xshift=0]
\node (qq) at (0,2) {\textbf{(C1)}};

\node[knoten2] (u) at (0,1) {};
\node[knoten2] (v) at (-1,0) {};
\node[knoten2] (w) at (1,0) {};

\node[knoten2] (x) at (0,-1) {};

\mArc{u}{v}
\mArc{u}{w}
\mArc{v}{x}
\mArc{w}{x}

\end{scope}

\begin{scope}[xshift=4cm]
\node (qq) at (0,2) {\textbf{(C2)}};

\node[knoten2] (u) at (0,.5) {};
\node[knoten2] (v) at (-1,-.5) {};
\node[knoten2] (w) at (1,-.5) {};

\mArcB{u}{v}{15}
\tArcB{u}{v}{15}
\mArcB{u}{w}{15}
\tArcB{u}{w}{15}

\end{scope}

\end{tikzpicture}
}
\caption{The two ways in which an in-fork and an out-fork can share both leaves. These are the two patterns in~$\rr$ that imply a NO-instance for budget $2n-5$.}

\label{impossible pattern}
\end{figure}
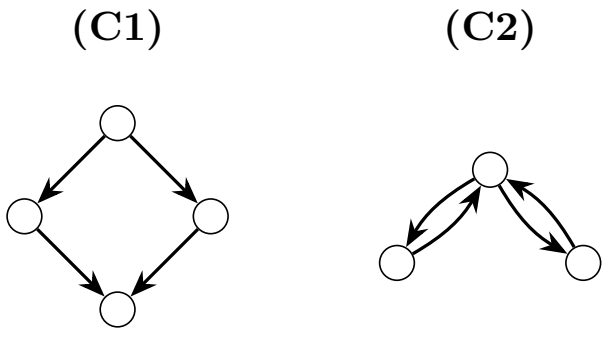

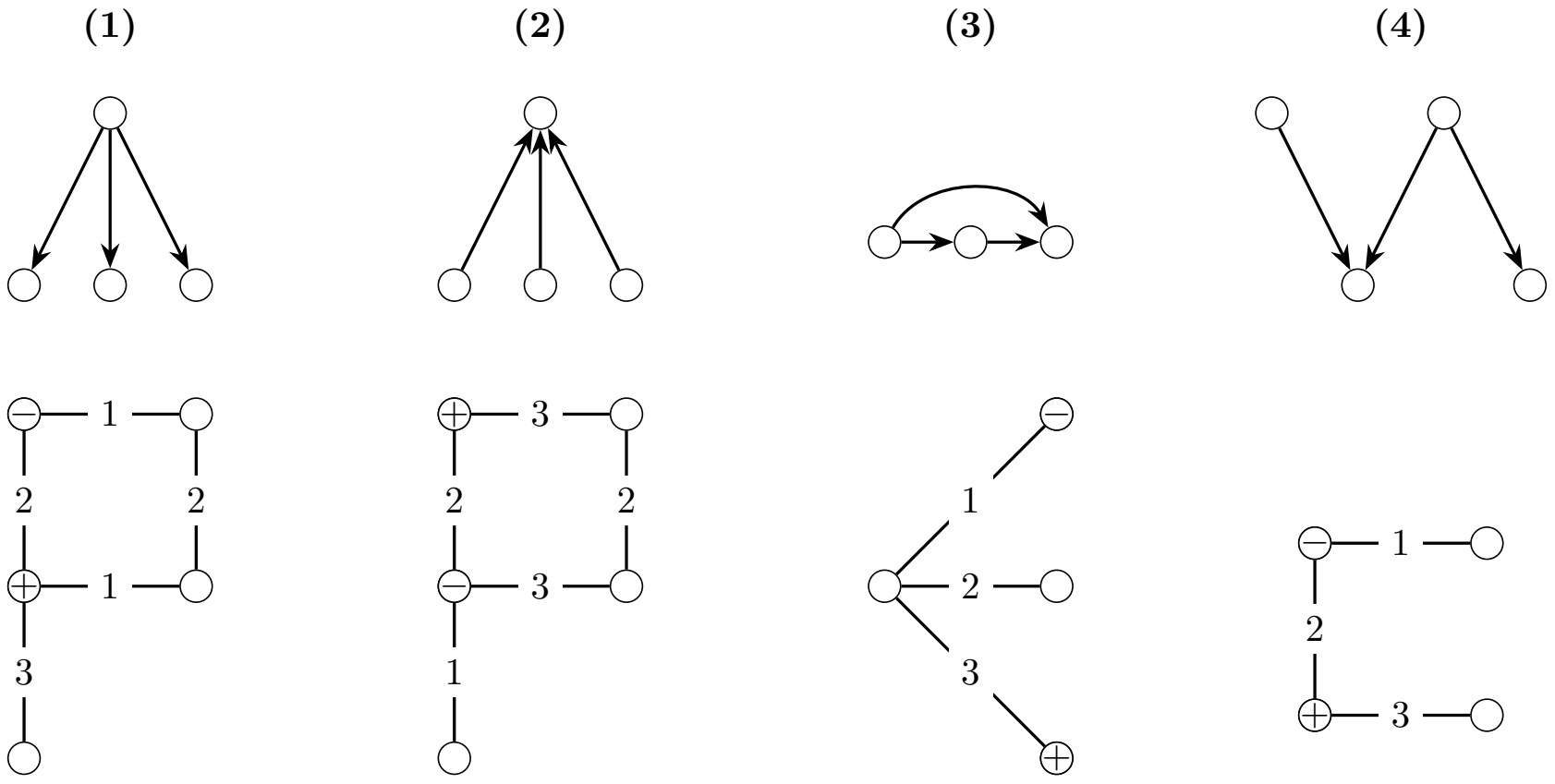
\begin{figure}\centering

\scalebox{.77}{
\begin{tikzpicture}[scale=.8]

\tikzstyle{knoten}=[circle,fill=white,draw=black,minimum height=6pt,minimum width=6pt,inner sep=5pt]

\tikzstyle{knoten2}=[circle,fill=white,draw=black,inner sep=3pt]

\begin{scope}[xshift=0]
\node (qq) at (0,2) {\textbf{(1)}};

\node[knoten2] (u) at (0,1) {};
\node[knoten2] (v) at (-1,-1) {};
\node[knoten2] (w) at (0,-1) {};
\node[knoten2] (a) at (1,-1) {};

\mArc{u}{v}
\mArc{u}{w}
\mArc{u}{a}

\begin{scope}[yshift=-2.5cm]

\node[knoten2] (u) at (-1,0) {};
\node[knoten2] (v) at (1,0) {};
\node[knoten2] (w) at (-1,-2) {};
\node[knoten2] (a) at (1,-2) {};
\node[knoten2] (b) at (-1,-4) {};

\draw[thick] (u) edge[bend right=0] node[fill=white]{$1$} (v);

\draw[thick] (u) edge[bend right=0] node[fill=white]{$2$} (w);

\draw[thick] (a) edge[bend right=0] node[fill=white]{$2$} (v);

\draw[thick] (a) edge[bend right=0] node[fill=white]{$1$} (w);

\draw[thick] (w) edge[bend right=0] node[fill=white]{$3$} (b);

\highlight{u}{w}

\end{scope}

\end{scope}

\begin{scope}[xshift=5cm]
\node (qq) at (0,2) {\textbf{(2)}};

\node[knoten2] (u) at (0,1) {};
\node[knoten2] (v) at (-1,-1) {};
\node[knoten2] (w) at (0,-1) {};
\node[knoten2] (a) at (1,-1) {};

\tArc{u}{v}
\tArc{u}{w}
\tArc{u}{a}

\begin{scope}[yshift=-2.5cm]

\node[knoten2] (u) at (-1,0) {};
\node[knoten2] (v) at (1,0) {};
\node[knoten2] (w) at (-1,-2) {};
\node[knoten2] (a) at (1,-2) {};
\node[knoten2] (b) at (-1,-4) {};

\draw[thick] (u) edge[bend right=0] node[fill=white]{$3$} (v);

\draw[thick] (u) edge[bend right=0] node[fill=white]{$2$} (w);

\draw[thick] (a) edge[bend right=0] node[fill=white]{$2$} (v);

\draw[thick] (a) edge[bend right=0] node[fill=white]{$3$} (w);

\draw[thick] (w) edge[bend right=0] node[fill=white]{$1$} (b);

\highlight{w}{u}

\end{scope}

\end{scope}

\begin{scope}[xshift=10cm]
\node (qq) at (0,2) {\textbf{(3)}};

\node[knoten2] (u) at (0,-.5) {};
\node[knoten2] (v) at (-1,-.5) {};
\node[knoten2] (w) at (1,-.5) {};

\mArc{v}{u}
\mArc{u}{w}
\mArcB{v}{w}{-60}

\begin{scope}[yshift=-2.5cm]

\node[knoten2] (u) at (-1,-2) {};
\node[knoten2] (v) at (1,0) {};
\node[knoten2] (w) at (1,-2) {};
\node[knoten2] (a) at (1,-4) {};

\draw[thick] (u) edge[bend right=0] node[fill=white]{$1$} (v);

\draw[thick] (u) edge[bend right=0] node[fill=white]{$2$} (w);

\draw[thick] (u) edge[bend right=0] node[fill=white]{$3$} (a);

\highlight{v}{a}

\end{scope}

\end{scope}

\begin{scope}[xshift=15cm]
\node (qq) at (0,2) {\textbf{(4)}};

\node[knoten2] (u) at (-1.5,1) {};
\node[knoten2] (v) at (-.5,-1) {};
\node[knoten2] (w) at (.5,1) {};
\node[knoten2] (a) at (1.5,-1) {};

\mArc{u}{v}
\mArc{w}{v}
\mArc{w}{a}

\begin{scope}[yshift=-3cm]

\node[knoten2] (u) at (-1,-1) {};
\node[knoten2] (v) at (1,-1) {};
\node[knoten2] (w) at (-1,-3) {};
\node[knoten2] (a) at (1,-3) {};

\draw[thick] (u) edge[bend right=0] node[fill=white]{$1$} (v);

\draw[thick] (u) edge[bend right=0] node[fill=white]{$2$} (w);

\draw[thick] (a) edge[bend right=0] node[fill=white]{$3$} (w);

\highlight{u}{w}

\end{scope}

\end{scope}

\end{tikzpicture}
}

\caption{The four patterns that consist of two forks that share at least one arc. For each pattern, a witness on at most five vertices is provided. The red arcs in the witness indicate the location of the pattern in the reachability graph of the witness. Moreover, the vertex labeled - (correspondingly, +) is some vertex that can reach (can be reached by) every other vertex in the respective witness.}
\label{fig:overlappingPattern}
\end{figure}

To show this result, we consider all possible interactions between two forks. 
We call a directed graph~$\ol{P}$ consisting of exactly two distinct forks a~\emph{pattern}.
The two patterns of the characterization are depicted in~\Cref{impossible pattern}.
Some of these patterns (see~\Cref{fig:nonminimal} in the Appendix) contain smaller patterns, and we will only consider the minimal ones.
As we show, it is sufficient to consider only the patterns (C1), (C2), and (1) -- (14).
The latter patterns are depicted in~\Cref{fig:overlappingPattern,fig:outForks,fig:inForks,fig:inoutFork}.\footnote{\Cref{fig:inForks} is deferred to the appendix due to space restrictions and the symmetry with~\Cref{fig:outForks}.}

Let~$\ol{P}$ be a directed graph.
We say that a temporal graph~$\G$ with~$n$ vertices and~$2n-5$ temporal edges is a~\emph{witness} for~$\ol{P}$ if for $R := \R(\G)$:
\begin{itemize}
\item the graph induced by the arcs of~$\ol{R}$ is isomorphic to~$\ol{P}$,
\item $\ol{R}$ contains a vertex with no incoming arcs, and
\item $\ol{R}$ contains a vertex with no outgoing arcs.

\end{itemize}

\begin{lemma}

\label{lemma:witnessExtend}
Let~$\G$ be a witness for a directed graph~$\ol{P}$ on~$n$ vertices.
Then, for each~$n'\geq n$, there is a witness for~$\ol{P}$ with~$n'$ vertices.
\end{lemma}
\newcommand{\proofWitnessExtend}{
\begin{proof}
We show that if we have a witness for~$\ol{P}$ with~$n$ vertices, then we also have a witness for~$\ol{P}$ with~$n+1$ vertices.
The lemma then follows by inductive arguments.
Assume we are given a witness~$\G$ for~$\ol{P}$ with~$n$ vertices.
Moreover, let~$x$ and~$y$ be vertices such that~$x$ has no incoming arcs in~$\rr$ and~$y$ has no outgoing arcs in~$\rr$.
That is, $x$ can be reached by every vertex in~$\G$ and~$y$ can reach every vertex in~$\G$.
We obtain a new temporal graph with~$n+1$ vertices as follows: add a new vertex~$z$ to~$\G$ together with two temporal edges~$(\{z,x\},t^+)$ and~$(\{z,y\},t^-)$, where~$t^+$ and~$t^-$ are time labels that are larger (smaller, respectively) than all time labels in~$\G$.
In this way, the newly introduced vertex~$z$ can reach every vertex in~$\G'$, since~$y$ can reach every vertex of~$\G$ via a journey, and~$z$ arrives at~$y$ prior to any journey in~$\G$.
Similarly, since every vertex of~$\G$ can reach~$x$, every vertex of~$\G$ can reach the new vertex~$z$.
Moreover, the only journey that uses any of the new temporal edges without having $z$ as one of its endpoints is the journey from~$y$ to~$x$. 
By definition of~$y$ and~$x$, there was already such a journey in~$\G$. 
        Hence, the subgraph of~$\ol{\R(\G')}$ induced by its arcs (\textit{i.e.} with all the isolated vertices removed) is identical to the one of~$\ol{\R(\G)}$, which by definition of a witness is isomorphic to~$\ol{P}$. 
Since we introduced only two new temporal edges, the number of temporal edges in~$\G'$ is~$2n-5 + 2 = 2(n+1)-5$.
Note that~$x$ and~$y$ also have no incoming (outgoing, respectively) arcs in~$\ol{\R(\G')}$.
Hence, $\G'$ fulfills all properties of a witness for~$\ol{P}$.
\end{proof}
}

\proofWitnessExtend

\begin{lemma}
Each pattern (1) -- (14) has a witness with at most~$7$ vertices. 
\end{lemma}
\begin{proof}
We give witnesses for these patterns on at most~$7$ vertices each in \Cref{fig:overlappingPattern,fig:outForks,fig:inForks,fig:inoutFork}.
\end{proof}

\begin{corollary}\label{cor:YESpattern}
Let~$R$ be a directed graph with~$n\geq 7$ vertices. 
If~$\ol{R}$ contains any of the patterns (1) -- (14) as a subgraph, then $(R,2n-5)$ is a YES-instance of~\CRS.
\end{corollary}

Next we show that if none of the patterns (1) -- (14) are present in~$\rr$, then the arcs of~$\rr$ induce either pattern (C1) or (C2).

\begin{lemma}\label{lem:ifNotYesThenNOpattern}
Let~$\rr$ be a directed graph on~$n$ vertices that has at least three arcs and where~\Cref{densification rule} cannot be applied to the instance~$(\ol{\rr},2n-5)$.
If~$\rr$ contains none of the patterns (1) -- (14) as a subgraph, then the arc set of~$\rr$ induces either pattern (C1) or pattern (C2). 
\end{lemma}

    \figPatternIn
\begin{proof}
Since~$\rr$ does not contain pattern (1) or (2), each vertex in~$\rr$ has both indegree and outdegree at most 2.
By the fact that~\Cref{densification rule} cannot be applied to the instance~$(\ol{\rr},2n-5)$, for each arc~$(x,y)$ of~$\rr$, we get $\deg^+(x) =2$ or $\deg^-(y) = 2$.
In other words, each arc of~$\rr$ is part of at least one fork.
So, $\rr$ contains at least two distinct forks since~$\rr$ has at least three arcs.

We now show that~$\rr$ contains only one out-fork and only one in-fork.

\begin{claim}
There is at most one out-fork in~$\rr$.
\end{claim}
\begin{claimproof}
We distinguish the interaction between two out-forks and show that all possibilities would imply the existence of a pattern (1) -- (7).
If both forks had the same center, a vertex of out-degree at least $3$ would exist in~$\rr$, implying the existence of the pattern~(1).
So assume that they do not have the same center.
If each center is a leaf of the other fork, we have two options: Either they share a common leaf, in which case the two forks form pattern (N4) which also contains pattern (3); or they have different leaves, in which case the two forks form pattern (6).
So assume that the centers are not both leaves of the other fork. 
If one center is the leaf of the other fork, we have again two options: Either they share a common leaf, in which case the two forks form pattern (N2) which also contains pattern (3); or they have different leaves, in which case the two forks form pattern (7). 
In the following, thus, assume that no center is a part of the other fork.
So we have three remaining cases depending on how many leaves the two forks share.
If they share no leaf, the two forks form pattern (5).
If they share one leaf, the two forks would form pattern (N3), which also contains pattern (4).
Otherwise, if they share both leaves, the two forks would form pattern (N1), which also contains pattern (4).
Consequently, $\rr$ cannot contain two out-forks, since~$\rr$ contains none of the patterns (1) -- (7) as a subgraph.
\end{claimproof}

Symmetrically, we can show that~$\rr$ contains at most one in-fork based on the fact that~$\rr$ does not contain any of the patterns (1) -- (10).

Hence, the arcs of $\rr$ consist of the arcs of exactly one out-fork and exactly one in-fork.
In particular, $\rr$ has between three and four arcs.
The two forks cannot share an arc, as otherwise, $\rr$ would contain pattern (3) or (4).
So, $\rr$ has exactly four arcs.
This implies that there is no arc between the centers of the forks.
In particular, no center is a leaf of the other fork.
If the forks share the center but have at most one leaf in common, then we would have pattern (12) or (14).
If the forks do not share the center but have at most one leaf in common, then we would have pattern (11) or (13).
As~$\rr$ does not contain any of these patterns, both forks need to share both their leaves. 
If they additionally share the center, we have pattern (C2); otherwise, we have pattern (C1).
\end{proof}

\figAppendix

To finish our characterization, we only need to show that we are dealing with a NO-instance if the arcs of~$\rr$ induce either pattern (C1) or (C2).

\newcommand{\proofClaimExactRequest}{
\begin{claimproof}
Assume towards a contradiction that~$\R(\G)$ is a proper supergraph of~$R$.
Hence, at least one arc~$(x,y)$ missing from~$R$ would additionally be realized by~$\G$.
Let~$R' = R \cup \{(x,y)\}$.
The above implies that $(R',2n-5)$ is also a YES-instance of~\CRS.
By assumption, the only arcs of~$\rr$ induce pattern (C1) or (C2).
Hence, $\ol{R'}$ is pattern (C1) or pattern (C2) minus one arc. 
No matter which arc~$(x,y)$ was, this guarantees that~\Cref{densification rule} will be applicable on instance $(R',2n-5)$, creating another YES-instance $(R' \cup \{(a,b)\},2n-5)$ of~\CRS for some arc~$(a,b)$ that is not in~$R'$.
This contradicts the fact that any YES-instance of~\CRS with budget~$2n-5$ misses at least three arcs (see~\Cref{lem:numberMissingArcs}), since~$R'\cup \{(a,b)\}$ only misses two arcs.
Consequently, $\R(\G) = R$.
\end{claimproof}
}

\figPatternInOut

\begin{lemma}\label{lem:NOpattern}
Let~$R$ be a directed graph on $n\geq 4$  vertices such that the arc set of~$\ol{R}$ induces either pattern (C1) or pattern (C2).
Then, $(R,2n-5)$ is a NO-instance of~\CRS.
\end{lemma}
\begin{proof}
Assume towards a contradiction that $(R,2n-5)$ is a YES-instance of~\CRS and let~$\G$ be a temporal graph with~$2n-5$ temporal edges for which~$\R(\G)$ is a supergraph of~$R$.
We can assume without loss of generality that~$\G$ is proper; and due to~\Cref{thm:simpleIsEnough} we can also assume that~$\G$ is simple.
First, we observe the following.

\begin{claim}

\label{claim:exactRequest}
It holds that $\R(\G) = R$.
\end{claim}

\proofClaimExactRequest

We now distinguish between the two possible patterns.

\textbf{Case 1:} the arc set of~$\rr$ induces pattern (C2)\textbf{.}
Let~$c$ be the center of both forks, and let~$x$ and~$y$ be the two common leaves.

Now consider~$\EA(c)$, $\LD(x)$ and~$\LD(y)$.
Since~$(c,x)$ and~$(c,y)$ are not in~$R$, \Cref{disjoint LD and EA} implies that~$\EA(c)$ is disjoint from both $\LD(x)$ and~$\LD(y)$.
Moreover, $\EA(c)$ contains~$n-3$ temporal edges, since~$c$ can reach everyone besides~$x$ and~$y$.
Similarly, $\LD(x)$ and~$\LD(y)$ both contain~$n-2$ temporal edges each, as~$c$ is the only vertex that can reach neither of~$x$ or~$y$.
Since~$\G$ only has~$2n-5$ temporal edges and~$\EA(c)$ is disjoint from~$\LD(x)$ and~$\LD(y)$, we get that~$\LD(x) = \LD(y)$.
This implies that in the tree induced by~$\LD(x)$, there must be a temporal edge between~$x$ and~$y$, and this edge must have the largest time label among all temporal edges in~$\LD(x)$, as otherwise, one of~$x$ or~$y$ could not be reached by all vertices in the tree induced by~$\LD(x)=\LD(y)$.
 
By symmetric arguments, from the fact that~$(x,c)$ and~$(y,c)$ are not in~$R$ we get that (i)~$\EA(x)$ has size~$n-2$, (ii)~$\EA(x) = \EA(y)$, and (iii)~there is a temporal edge between~$x$ and~$y$ in~$\EA(x)$ for which  the time label is minimal among all temporal edges in~$\EA(x)$.
Since we assumed that~$\G$ is a simple temporal graph, we know that there is exactly one temporal edge~$e^* = (\{x,y\},t)$ between~$x$ and~$y$, and that $t$ is both smaller than the time label of every other temporal edge in~$\EA(x)$, and larger than the time label of every other temporal edge in~$\LD(x)$.
This implies that~$\LD(x) \cap \EA(x) = \{e^*\}$, which implies that~$|\LD(x) \cup \EA(x)| = |\LD(x)| + |\EA(x)| - |\LD(x) \cap \EA(x)| = 2n-5$.
That is, the temporal edges of~$\G$ are exactly~$\LD(x) \cup \EA(x)$.
Consequently, $c$ has no incident temporal edge, as otherwise $c$ could reach~$x$ or be reached by~$x$ in~$\G$.
This contradicts the fact that~$|\EA(c)| = n-3$, since we assume~$n\geq 4$.
Consequently, $(R,2n-5)$ is a NO-instance of~\CRS if the arcs of~$\rr$ induce pattern (C2).

\textbf{Case 2:} the arc set of~$\ol{R}$ induces pattern (C1)\textbf{.}

Let~$c$ and~$d$ be the centers of the out-fork and in-fork, respectively. 
Moreover, let~$x$ and~$y$ be the common leaves of both forks.
The arguments for this case are similar.
By the same arguments as above, we can derive 
\begin{itemize}
\item (i)~$\LD(x)$ has size~$n-2$, (ii)~$\LD(x) = \LD(y)$, and (iii)~there is a temporal edge between~$x$ and~$y$ in~$\LD(x)$ for which  the time label is maximal for all temporal edges in~$\LD(x)$, and
\item (iv)~$\EA(x)$ has size~$n-2$, (v)~$\EA(x) = \EA(y)$, and (vi)~there is a temporal edge between~$x$ and~$y$ in~$\EA(x)$ for which  the time label is minimal for all temporal edges in~$\EA(x)$.
\end{itemize}

Since we assumed that~$\G$ is a simple temporal graph, we know that there is exactly one temporal edge~$e^* = (\{x,y\},t)$ between~$x$ and~$y$, and that $t$ is both smaller than the time label of every other temporal edge in~$\EA(x)$, and larger than the time label of every other temporal edge in~$\LD(x)$.
This implies that~$\LD(x) \cap \EA(x) = \{e^*\}$, which implies that~$|\LD(x) \cup \EA(x)| = |\LD(x)| + |\EA(x)| - |\LD(x) \cap \EA(x)| = 2n-5$.
That is, the temporal edges of~$\G$ are exactly~$\LD(x) \cup \EA(x)$.
Moreover, $c$ has no incident temporal edges in~$\LD(x)$, as otherwise, $c$ could reach~$x$.
Hence, the time label of each temporal edge incident with~$c$ is greater than~$t$.
Symmetrically, $d$ has no incident temporal edges in~$\EA(x)$, as otherwise, $x$ could reach~$d$.
Hence, the time label of each temporal edge incident with~$d$ is less than~$t$.
This, however, contradicts the assumption that $c$ can reach~$d$ in~$\G$.
Consequently, $(R,2n-5)$ is a NO-instance of~\CRS if the arcs of~$\rr$ induce pattern~(C1).
\end{proof}

We are now ready to prove the characterization of~\Cref{characterization}.
\begin{proof}[Proof of~\Cref{characterization}]
$(\Rightarrow):$ Assume that~$(R,2n-5)$ is a YES-instance of~\CRS.
We need to show that~$R$ misses at least three arcs and that the arcs of~$\rr$ induce neither pattern (C1) nor (C2).
The first point follows from~\Cref{lem:numberMissingArcs}, and the second point follows from~\Cref{lem:NOpattern} since~$n\geq 7 > 4$.

$(\Leftarrow)$
Assume that~$R$ is missing at least three arcs and that the arcs of~$\rr$ do not induce pattern (C1) or (C2).
Since~\Cref{densification rule} is not applicable on instance~$(R,2n-5)$, and~$\rr$ contains at least three arcs, the contraposition of~\Cref{lem:ifNotYesThenNOpattern} implies that~$\rr$ contains at least one pattern from (1) -- (14) as a subgraph, as the arcs of~$\rr$ do not induce pattern (C1) or (C2).
Due to~\Cref{cor:YESpattern}, this implies that~$(R,2n-5)$ is a YES-instance of~\CRS, since~$n\geq 7$.
\end{proof}

Since all witnesses have planar footprints, we also obtain the following.
\begin{corollary}
Let~$I := (R,2n-5)$ be an instance of~\CRS with~$n\geq 7$.
Then, $I$ is a YES-instance if and only if there is a realization of~$R$ with~$2n-5$ temporal edges and with a planar footprint.
\end{corollary}

Note that the characterization also implies that we are dealing with a trivial YES-instance if~$R$ is missing more than 4 arcs after the exhaustive application of the reduction rule.

As a consequence of this characterization, we can derive a linear-time algorithm to solve instances of~\CRS with  budget~$2n-5$.

\begin{theorem}

\label{oneArcMissingAlo}
Let~$(R,2n-5)$ be an instance of~\CRS.
We can decide in linear time in the size of~$R$ whether~$(R,2n-5)$ is a YES-instance of~\CRS.
Moreover, a corresponding temporal graph~$\G$ with~$2n-5$ temporal edges can be computed in the same asymptotic running time.
\end{theorem}

\newcommand{\proofOneArcMissingAlo}{
\begin{proof}
If $n < 7$, we solve the problem via brute force by enumerating all temporal graphs on~$n$ vertices and~$2n-5$ temporal edges.
This takes constant time.
Otherwise, \textit{i.e.} if~$n\geq 7$, we do the following: 
First, we compute the in/out-degrees of the vertices in~$R$. 
If at least one vertex has out-degree or in-degree fewer than $n-3$, we know that~$\rr$ contains pattern (1) or (2), and we can answer YES and compute a witness in time~$O(|R|)$.
So assume that each vertex has both out-degree and in-degree at least $n-3$.
Hence, the entire input has size~$\Theta(n^2)$, which allows us to compute~$\rr$ in linear time in the size of~$R$.
We now apply~\Cref{densification rule} exhaustively, which takes time in~$O(n^2)$.
If the resulting request graph~$R^*$ misses fewer than~$3$ arcs, we are dealing with a trivial NO-instance (see~\Cref{lem:numberMissingArcs}).
Otherwise, we check for each pair of (not necessarily distinct) vertices~$c$ and~$d$ whether~$\ol{R^*}$ contains any of the patterns from (1) -- (14) in which $c$ and~$d$ are the centers of two distinct forks.
This takes $O(n^2)$~time.
If we find such a pair~$c$ and~$d$ for some pattern~$\ol{P}$, we output YES and compute a witness for~$\ol{P}$ of size~$n$ in $O(n)$~time.
Otherwise, \Cref{lem:ifNotYesThenNOpattern} implies that the arcs of~$R^*$ induce pattern (C1) or (C2), which allows us to answer NO correctly.
\end{proof}
}

\proofOneArcMissingAlo

\section{Outlook}
Recall that for weakly connected request graphs, the directed graph version (DCRS) with budget~$n-1+k$ is equivalent to deciding whether the request graph has a feedback vertex set of size at most~$k$~\cite{minCRS}.
Since the smallest feedback vertex set never exceeds~$n-1$, DCRS on weakly connected graphs can be solved trivially if the budget is smaller than~$n-1$ or larger than~$2n-2$.
So the reasonable values for the budget are in the interval~$[n-1,2n-2]$.
Moreover, since deciding whether there is a feedback vertex set of size at most~$k$ (resp., of size at most~$n-k$) can be done in FPT-time (resp., XP-time), DCRS can be solved in polynomial time whenever the budget is close to the trivial bounds.
For the undirected version of~CRS, the reasonable interval is~$[n-1,2n-4]$, but the problem is already NP-hard for budget~$n-1$ (see~\Cref{hardness}). 
So having a budget close to the lower part of the interval does not allow for efficient algorithms, unless P = NP.
However, our results do not exclude this for budgets close to the upper part of the interval and it would be interesting to see whether CRS allows for an XP (or even an FPT) algorithm for parameter~$k$ on instances with budget~$2n-4-k$.
Maybe parts of the techniques we used to prove the polynomial-time algorithm for budget~$2n-5$ (see~\Cref{characterization}) can be extended to larger values of~$k$.

Another interesting question for future work is the expressiveness of the problem.
While non-simple temporal graphs are more expressive than simple ones when trying to exactly realize a given request graph~\cite{CCS24,D25,Nils}, simple labelings are at least as expressive as non-simple ones for CRS (see~\Cref{thm:simpleIsEnough}).
So to analyze expressiveness for~CRS, one could consider restrictions on the structure of the footprint of the realization.
For budgets~$n-1$, $2n-5$, and~$2n-4$, all YES-instances allow for planar realizations.
Is this always the case, that is, does every YES-instance allow for a planar realization?
It would be interesting to define a hierarchy of graph classes of the footprint in terms of their expressiveness for~CRS.
For example, for~$2n-5$, not all YES-instances seem to allow an outerplanar realization.\footnote{For example for pattern (5), there seems to be no outerplanar witness on 6 vertices.}
So planar graphs seem to be strictly more expressive than outerplanar ones for CRS.

\subparagraph{AI Disclosure.}
The content of this work (proofs and write-up) was performed without the use of any LLM. 
LLMs were only used to improve the grammar of the work.

\bibliographystyle{plain}
\bibliography{ref}

\end{document}